\documentclass[trackchanges]{aastex7}

\begin{document}

\title{Comparison between Sun-as-a-star and Spatially Resolved Velocities of Solar Prominence Eruptions}

\author[orcid=0009-0004-2275-3991]{Takato Otsu}
\affiliation{Institute of Space and Astronautical Science, Japan Aerospace Exploration Agency, 3-1-1 Yoshinodai, Chuo-ku, Sagamihara, Kanagawa 252-5210, Japan}
\affiliation{Astronomical Observatory, Kyoto University, Sakyo, Kyoto, 606-8502, Japan}
\email[show]{otsu.takato@jaxa.jp}  

\author[orcid=0000-0002-5279-686X]{Ayumi Asai} 
\affiliation{Astronomical Observatory, Kyoto University, Sakyo, Kyoto, 606-8502, Japan}
\email{asai@kwasan.kyoto-u.ac.jp}

\begin{abstract}
Doppler-shifted components in H$\alpha$ spectra of stellar flares are sometimes interpreted as signatures of prominence/filament eruptions. However, the physical meaning of the velocity parameters derived from their Gaussian fitting, which is commonly used to analyze such Doppler-shifted signatures, remains unclear because of the lack of spatial information. In this study, we investigate the physical meaning of the velocity parameters (central velocity and velocity width) obtained from Gaussian fitting by using spatially resolved H$\alpha$ observations of solar prominence eruptions. We performed cloud model fitting of H$\alpha$ spectra to derive Doppler velocities at each spatial position and examined their distributions. From the velocity distributions, we derived the spatially averaged velocity and the width of the velocity distributions, which represent the overall and internal motions of the prominence, respectively. In parallel, we constructed Sun-as-a-star H$\alpha$ spectra by spatially integrating H$\alpha$ spectra and applied Gaussian fitting to derive the corresponding central velocity and velocity width. We find that the Gaussian central velocity closely corresponds to the spatially averaged velocity of the prominence, indicating that the central velocity traces the overall motions of erupting prominences. Furthermore, the Gaussian velocity width mainly reflects the width of the velocity distribution. This implies that not only the overall motions but also the internal motions of prominences such as untwisting/expanding motions can be inferred from spatially integrated stellar spectra. Our results are further supported by an analytical formulation of Sun-as-a-star spectra based on simplified assumptions. This study provides a robust physical basis for the analysis of stellar prominence eruptions.
\end{abstract}
%Solar flares (1496); Stellar flares (1603)

\section{Introduction} \label{sec:intro}
Solar flares are sudden energy releases of magnetic energy in the solar atmosphere,
and they are sometimes accompanied by prominence or filament eruptions \citep[e.g.,][]{ShibataMagara2011}.
Prominence eruptions can be observed in chromospheric lines such as H$\alpha$ 6562.8 {\AA} ($\sim10^4$ K) \citep[e.g.,][]{MorimotoKurokawa2003,Cabezas2017ApJ...836...33C,Cabezas2024A&A...690A.172C} and transition region lines such as He II 304 {\AA} ($\sim10^5$ K) \citep[e.g.,][]{XuETAL2022,LuETAL2023,Gunar2026SoPh..301...21G}.
In some cases, erupting prominences are associated with coronal mass ejections (CMEs) \citep[e.g.,][]{Munro1979SoPh...61..201M,StCyr1991SoPh..136..379S,Gilbert2000ApJ...537..503G,Forbes2006SSRv..123..251F}.
In particular, prominences are thought to be directly related with the cores of CMEs \citep[e.g.,][]{Gopalswamy2003ApJ...586..562G,Vourlidas2013SoPh..284..179V}.
This suggests that prominence eruptions represent the early evolutions of CMEs.
Since CMEs are major sources of space weather disturbances\citep[e.g.,][]{Schwenn2006LRSP....3....2S,Webb2012LRSP....9....3W}, it is critical for space weather forecasting to accurately understand the dynamics of prominence eruptions and their connections with CMEs.

Various kinds of magnetically active stars also exhibit sudden brightenings, which are called stellar flares \citep[e,g,][]{Kowalski2024LRSP...21....1K}.
The energy of stellar flares sometimes exceeds that of the largest solar flares ($\sim10^{32}$ erg) by more than an order of magnitude. Such extremely energetic stellar flares are referred to as superflares \citep[e.g.,][]{MaeharaETAL2012}.
Recent stellar studies have reported probable detections of stellar prominence/filament eruptions and stellar CMEs associated with stellar (super-) flares \citep[e.g.,][]{VidaETAL2016,Vida2019A&A...623A..49V,MuhekiETAL2020,MaeharaETAL2021,Koller2021A&A...646A..34K,NamekataETAL2022a,Namekata2024ApJ...961...23N,Namekata2024ApJ...976..255N,InoueETAL2023ApJ,Notsu2024ApJ...961..189N,Kajikiya2025ApJ...979...93K,VeronigETAL2021,Callingham2025Natur.647..603C}.
Stellar flares and associated stellar CMEs are thought to affect not only the evolution of stars but also the evolution of exoplanets orbiting around the host stars.
In particular, how stellar CMEs and X-rays/extreme ultraviolet radiation of stellar flares affect exoplanets atmosphere is critical for assessing the habitability of exoplanets \citep[e.g.,][]{Airapetian2016NatGe...9..452A,AirapetianETAL2020}.
Since stellar prominence/filament eruptions are also thought to be related with the cores of stellar CMEs, probable signatures of stellar prominence/filament eruptions have been actively investigated.
In the case of M dwarfs, a lot of studies have reported blueshifted emission components in chromospheric lines such as H$\alpha$ \citep[e.g.,][]{VidaETAL2016,Vida2019A&A...623A..49V,MuhekiETAL2020,MaeharaETAL2021,Notsu2024ApJ...961..189N,Kajikiya2025ApJ...979...93K}.
Such blueshifted emission components are thought to be formed by the erupting plasma moving toward the observer.
Recently, \citet{Leitzinger2022MNRAS.513.6058L} performed non-LTE simulations of blueshifted Balmer-line emission of stellar flares on an M dwarf to interpret the observations reported by \citet{VidaETAL2016}.
They found that the observed blueshifted emission can be explained by either a prominence geometry (i.e., an eruption outside the solar disk) or a filament geometry (i.e., an eruption on the solar disk).
Therefore, both prominence and filament eruptions are considered to be possible causes of blueshufted enhancements of M dwarf's chromospheric line spectra.
In addition, \citet{Kajikiya2025ApJ...979...93K} reported redshifted emission in the H$\alpha$ spectra of an M dwarf, exhibiting a rapid Doppler velocity (maximum speed of $\sim300$ km s$^{-1}$) and a short duration ($\sim6$ minutes).
Since both the Doppler velocity and duration are consistent with those of typical solar erupting prominences \citep[e.g.,][]{OtsuETAL2022}, \citet{Kajikiya2025ApJ...979...93K} proposed that this redshifted emission originates from an erupting prominence moving away from the observer (a backward prominence eruption).
In the case of G dwarfs, blueshifted absorption in H$\alpha$ spectra was first reported as a probable detection of a filament eruption on EK Draconis (EK Dra, G1.5V, 50-125 Myr old) by \citet{NamekataETAL2022a}.
Since then, blueshifted emission has also been reported as a probable detection of a prominence eruption on EK Dra \citep[][]{Namekata2024ApJ...961...23N}.
These observations for the case of EK Dra are consistent with spatially integrated solar data, i.e., Sun-as-a-star data of filament/prominence eruptions \citep[][]{OtsuETAL2022, Otsu2024ApJ...964...75O,NamekataETAL2022a,Namekata2024ApJ...961...23N}.
Furthermore, these probable signatures of the stellar filament/prominence eruptions are reproduced by simple pseudo-two-dimensional (magneto-) hydrodynamic simulations, which also successfully reproduce H$\alpha$ observations of solar eruptions \citep[][]{Ikuta2024ApJ...963...50I, Namekata2024ApJ...976..255N}.

One of the most critical parameters of stellar erupting prominences/filaments is the line-of-sight component of their velocities, i.e., Doppler velocity.
Although the plane-of-sky motions of stellar prominences and filaments cannot be directly observed in spatially integrated data, their line-of-sight motions can be detected as Doppler-shifted emission or absorption features in spectroscopic observations, as described above.
In spatially integrated stellar spectra, parameters related to Doppler velocity are sometimes derived by fitting the Doppler-shifted components with Gaussian functions \citep[e.g.,][]{Koller2021A&A...646A..34K,MaeharaETAL2021, NamekataETAL2022a, InoueETAL2023ApJ, Notsu2024ApJ...961..189N, Namekata2024ApJ...961...23N,Namekata2024ApJ...976..255N,Kajikiya2025ApJ...979...93K}.
A Gaussian function has two parameters that are directly related to the velocities of erupting prominences/filaments: the central velocity and the velocity width.
Although the Gaussian central velocity is often referred to as the 'velocity` of a prominence eruption,
its physical meaning remains unclear because the Gaussian function is applied phenomenologically.
\citet{Namekata2024ApJ...961...23N} proposed that the Gaussian velocity width reflects the width of the velocity distribution.
Because spatially integrated stellar spectra include contributions from different spatial locations, the Gaussian velocity width likely contains information about the width of the velocity distribution.
However, in spatially unresolved stellar observations, the physical meaning of the Gaussian velocity width cannot be directly confirmed.

In this study, we investigate the physical meaning of the Gaussian central velocity and velocity width through Sun-as-a-star analyses of solar prominence eruptions.
The Sun-as-a-star analysis provide valuable insights for interpreting stellar data and has recently been used to characterize flare dynamics in spatially integrated data \citep{OtsuETAL2022,Otsu2024ApJ...964...75O,Otsu2024ApJ...974L..13O,NamekataETAL2022c,NamekataETAL2022a,XuETAL2022,Pietrow2024A&A...682A..46P,Leitzinger2024MNRAS.tmp.1385L,DeWilde2025A&A...700A.275D,Ma2024ApJ...966...45M,Liu2025ApJ...993..126L}.
In the case of the Sun, spatially resolved velocity distributions can be obtained from H$\alpha$ spectral imaging data.
In addition, Sun-as-a-star (spatially integrated) H$\alpha$ spectra can also be constructed, allowing Gaussian function fitting to be applied in the same manner as in stellar observations. By comparing results from spatially resolved and Sun-as-a-star perspectives, we examine the physical meaning of the Gaussian central velocity and velocity width.
Observations are presented in Section \ref{Sec:obs}, and the analysis methods are described in Section \ref{Sec:method}.
The results are presented in Section \ref{Sec:results}, followed by discussion in Section \ref{Sec:discussion} and conclusions in Section \ref{Sec:Conclusions}.

%%%%%%%%%%%%%%%%%%%%%%%%%%%%%%%%%%%%%%%%%%%%%%%%%%%%%%%%%%%%%%%%%%%%%%%%%%%%%%%%
\section{Instrument and Observations}\label{Sec:obs}
\subsection{Instrument}
We used H$\alpha$ data taken by Solar Dynamics Doppler Imager \citep[SDDI;][]{IchimotoETAL2017} installed on Solar Magnetic Activity Research Telescope \citep[SMART;][]{UenoETAL2004} at Hida Observatory, Kyoto University.
The SDDI takes full-disk solar images at 73 wavelengths from the H$\alpha$ line center $-9.0$ {\AA} to the H$\alpha$ line center $+9.0$ {\AA} with a time cadence of 12 s and a pixel size of 1$^{\prime\prime}$.23 (Figure \ref{01} (a)).

\subsection{Observations}\label{obs}
%======================

\begin{figure}[t!]
\centering
\includegraphics[width=16cm]{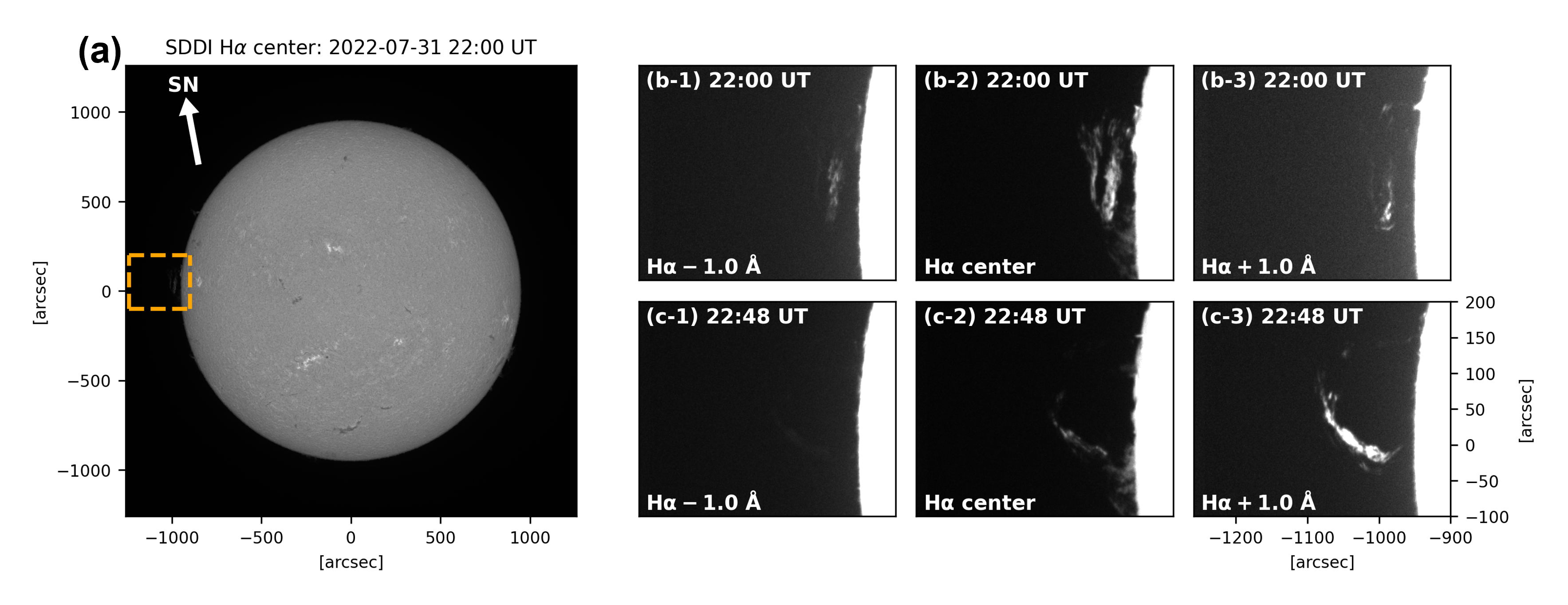}
\caption{Overview of the prominence eruption on 2022 July 31. (a) A full-disk solar image at the H$\alpha$ line center observed by SMART/SDDI. Celestial north is up, and west is to the right. The direction of the solar north is shown by the white arrow labeled SN.
The orange dashed region corresponds the field of view of panels (b-1)-(b-3) and (c-1)-(c-3).
(b-1)–(b-3) H$\alpha$ spectral images during the pre-eruption phase (22:00 UT). Panels (b-1) through (b-3) show the images at H$\alpha - 1.0\ \mathrm{\AA}$, the H$\alpha$ line center, and H$\alpha + 1.0\ \mathrm{\AA}$, respectively.
(c-1)–(c-3) Same as panels (b-1)–(b-3), but for the erupting phase of the prominence (22:48 UT).
}
\label{01}
\end{figure}

%=======================
In this study, we analyzed three prominence eruptions observed by SDDI: the events on 2022 July 31, 2017 June 19, and 2021 May 5.\footnote[1]{The data of SDDI are available at https://www.hida.kyoto-u.ac.jp/SMART/T1.html for some wavelengths. All wavelength data of SDDI can be obtained by requesting data\_info@kwasan.kyoto-u.ac.jp.}
The P angles at 2022 July 31 22:00~UT, 2017 June 19 04:30~UT, and 2021 May 5 22:00~UT are $10.7^\circ$, $-7.9^\circ$, and $23.1^\circ$, respectively.
Each of these events was associated with a CME \citep{Yashiro2004JGRA..109.7105Y}, which was confirmed by white-light observations of the Large Angle and Spectrometric Coronagraph \citep[LASCO;][]{BruecknerETAL1995} on board the
Solar and Heliospheric Observatory \citep[SOHO;][]{Domingo1995SoPh..162....1D}. In all events, the flare ribbons were occulted by the solar limb.
To focus on Doppler-shifted emission in Sun-as-a-star data originating from prominences, we selected such off-limb prominences with occulted flare ribbons rather than on-disk filaments.
The event on 2022 July 31 is presented for the first time in this study, whereas the events on 2017 June 19 and 2021 May 5 were previously analyzed by \citet{OtsuETAL2022} in the context of Sun-as-a-star analyses.
Figure \ref{01} shows the H$\alpha$ spectral images taken by the SDDI on 2022 July 31.
The panel (a) in Figure \ref{01} shows the full-disk solar image in the H$\alpha$ line center at 22:00 UT on 2022 July 31.
On the other hand, panels (b-1)-(b-3) and (c-1)-(c-3) of Figure \ref{01} show zoomed-in images covering the target prominence at different wavelengths.
At 22:00 UT, the prominence had not yet erupted, but it can be identified not only in the H$\alpha$ line center image but also in the H$\alpha\pm1.0$ {\AA} images, suggesting pre-eruption motions of the prominence (Figure \ref{01} (b-1)-(b-3)).
The prominence gradually increases its height from about 22:35 UT and developed to the eruption.
The panel (c-3) shows H$\alpha+1.0$ {\AA} image at 22:48 UT, exhibiting the erupting prominence.
In this event, the erupting prominence were mainly identified in the H$\alpha$ red wing images.
This means that the prominence erupted with moving away from the Earth (backward eruption).
The characteristics of the events on 2017 June 19 and 2021 May 5 are briefly described below (see \citet{OtsuETAL2022} for images and details).
The prominences in these two events erupted while moving toward the Earth; i.e., they were mainly identified in blueshifted images during their eruptions.
For the event on 2017 June 19, part of the erupted prominence fell back onto the solar surface from around 04:40 UT, and these downflowing features were observed in redshifted images.
On the other hand, the 2021 May 5 event exhibited a two-step eruption.
In particular, the first eruption at around 22:30 UT showed a blueshifted Doppler velocity exceeding 400 km s$^{-1}$.
Some portions of this first eruption in the event on 2021 May 5 also fell back onto the solar surface, but they appeared much fainter than those in the event on 2017 June 19.
At around 22:50 UT on 2021 May 5, the second eruption was observed in the blue-wing images. After this second eruption, part of the prominence fell back onto the solar surface from around 22:55~UT, appearing in the red-wing images.

\begin{table}[t!]
    \centering
    \caption{Definitions of the parameters used in this study}
    \label{tab:params}
    \begin{tabular}{lll}
%        \toprule
        \hline
        \hline
        ~&Parameter & Meaning \\
        \hline
        Cloud model & &\\
        (resolved data) & &\\
        \hline
        ~&$I$ & H$\alpha$ spectral intensity\\
        ~&$\mathcal{S}$ & Source function \\
        ~&$\tau_0$ & Optical thickness at (shifted) line center \\
        ~&$v_\mathrm{res}$ & Spatially resolved Doppler velocity \\
        ~&$\sigma_\mathrm{res}$ & Spatially resolved Doppler velocity width\\
        ~&$\langle v_\mathrm{res}\rangle$ & Spatial average of $v_\mathrm{res}$ \\
        ~&$\Delta v_\mathrm{res}$ & $IQR$\footnote[1]{$IQR$ denotes the interquartile range of the velocity distribution. The detailed definition of $\Delta v_\mathrm{res}$ based on $IQR$ is given in Section~\ref{AvgWidth}.}-based width of distribution of $v_\mathrm{res}$ \\
        ~&$\langle\sigma_\mathrm{res}\rangle$ & Spatial average of $\sigma_\mathrm{res}$ \\
        \hline
        Sun-as-a-star data & &\\
        (integrated data) & &\\
        \hline
        ~&$\Delta S$ & Differenced Sun-as-a-star H$\alpha$ spectral intensity \\
        ~&$v_\mathrm{int}$ & Sun-as-a-star velocity (Gaussian central velocity) \\
        ~&$\sigma_\mathrm{int}$ & Sun-as-a-star velocity width (Gaussian velocity width) \\
        % $A$ & Area of the prominence \\
        % $f(v_\mathrm{res})$ & Velocity distribution function \\
        \hline
    \end{tabular}
\end{table}

\section{Method}\label{Sec:method}
The aim of this paper is to clarify the meaning of velocity parameters obtained from Gaussian fitting of spatially integrated data, which is commonly used in analyses of stellar spectra.
To this end, we analyze solar data in both spatially resolved and spatially integrated forms and compare their results.
The primary parameters used in this study are summarized in Table \ref{tab:params}.

%=================================

\subsection{Spatially Resolved Parameters}
\subsubsection{Cloud Model Fitting}
We obtain spatially resolved velocity distribution by fitting SDDI H$\alpha$ data with a cloud model \citep[][]{Beckers1964PhDT........83B,Mein1988A&A...203..162M} for each spatial point.
Using the cloud model, the output intensity $I$ from off-limb prominence can be written as follows:
\begin{equation}
    I=\mathcal{S}\times (1-\exp[{-\tau(\lambda )}]),
\end{equation}
where $\mathcal{S}$ and $\tau(\lambda)$ are source function, optical thickness as a function of wavelength $\lambda$, respectively.
The optical thickness $\tau(\lambda)$ is given as:

\begin{equation}\label{EqCh2:Opt}
    \tau(\lambda)=\tau_0\times \exp\left[{-\frac{(\lambda-\lambda_0-\lambda_\mathrm{res})^2}{2(\Delta\lambda_\mathrm{res})^2}}\right],
\end{equation}
where $\tau_0$, $\lambda_0$, $\lambda_\mathrm{res}$, and $\Delta\lambda_\mathrm{res}$ are optical thickness at the (shifted) line center, the wavelength of the H$\alpha$ line center, Doppler shift, and Doppler width, respectively.
Here, the subscript ``\textbf{res}'' denotes ``spatially \textbf{res}olved''.
The spatially resolved Doppler velocity and Doppler velocity width are calculated as $v_\mathrm{res}=\lambda_\mathrm{res}/\lambda_0\times c$ and $\sigma_\mathrm{res}=\Delta\lambda_\mathrm{res}/\lambda_0\times c$, respectively, where $c$ is the speed of light.
Positive and negative values of $v_\mathrm{res}$ correspond to redshifts and blueshifts, respectively.
$v_\mathrm{res}$ and $\sigma_\mathrm{res}$ are the primary parameters used in this study.
In this study, we apply the cloud model without considering Doppler brightening effect \citep[DBE; e.g.,][]{Heinzel1987SoPh..110..171H}.
This approximation assumes that the source function is not modified by the velocity of prominence.
DBE is expected to introduce only a factor-of-order-unity variation in the source function for typical solar prominence/filament eruptions \citep[e.g.,][]{Cabezas2024A&A...690A.172C}.
Furthermore, our primary focus is on velocity parameters, which are expected to be less sensitive to such moderate variations in the source function.

\begin{figure}[t!]
\centering
\includegraphics[width=14cm]{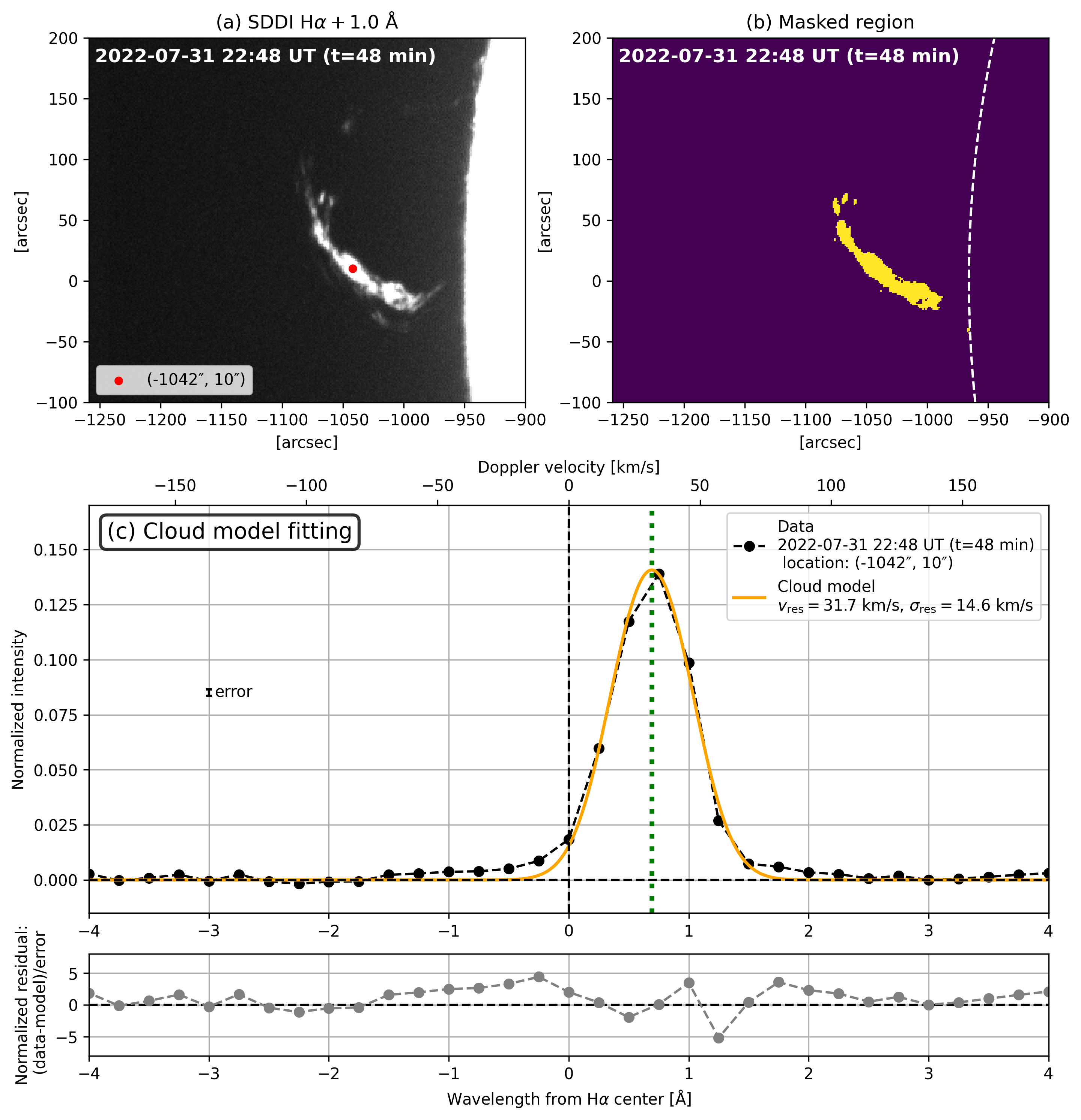}
\caption{The example of the cloud model fitting for the event on 2022 July 31.
(a) The H$\alpha+1.0$ {\AA} image observed by SMART/SDDI at 22:48 UT on 2022 July 31 ($t=48$ minutes from 2022 July 31 22:00 UT), showing the erupting prominence.
The red point indicates the pixel for the H$\alpha$ spectrum in panel (c).
(b) The masked region covering the erupting prominence at 22:48 UT ($t=48$ minutes). The yellow region corresponds to the erupting prominence.
(c) Example of the cloud-model fitting. The black points show the H$\alpha$ spectrum at the red point in panel (a). The orange line represents the result of the cloud-model fitting.
The black vertical dashed line and the green vertical dotted line indicate Doppler velocities of 0 km s$^{-1}$ and 31.7 km s$^{-1}$, respectively.
The black horizontal dashed line indicates the zero level of the intensity.
The uncertainty estimated from the scattering of  the continuum level is plotted as the black solid vertical line.
The normalized residuals are plotted with the gray points in the bottom panel.
}
\label{02}
\end{figure}

From the original SDDI spectra, $I_\mathrm{original}$, we subtracted the sky spectra, $I_\mathrm{sky}$, and used the resulting intensity ($I = I_\mathrm{original} - I_\mathrm{sky}$) for cloud model fitting.
The cloud model fitting was applied to masked regions with sufficiently large intensity, defined by $\displaystyle \sum_{\lambda}(I_\mathrm{original} - I_\mathrm{sky})^2 > thresh$, where $thresh$ was determined by trial and error for each event to adequately cover the observed prominence.
Figure \ref{02} shows an example of the masked region covering the prominence and the result of cloud model fitting for the event on 2022 July 31.
Figure \ref{02} (a) shows the H$\alpha$ line center image of the prominence at 22:48 UT on 2022 July 31, while Figure \ref{02} (b) shows the corresponding masked region.
The yellow region in Figure \ref{02} (b) is identified as the prominence, and the H$\alpha$ data within this region are used for the cloud model fitting.
Figure \ref{02} (c) shows an example of the cloud model fitting and the corresponding residuals, defined as the differences between the data and the model divided by the errors.
We evaluated the uncertainties on
the intensity based on the data scattering of the continuum level following \citet{Namekata2024ApJ...961...23N}.
The estimated uncertainty is plotted as the error bar in Figure \ref{02} (c).
The location of the H$\alpha$ spectrum shown in Figure \ref{02} (c) is $(-1042^{\prime\prime}, 10^{\prime\prime})$, as indicated by the red point in Figure \ref{02} (a).
In Figure \ref{02} (c), the black points indicate the sky-subtracted spectrum ($I=I_\mathrm{original}-I_\mathrm{sky}$), while the orange line indicates the result of cloud model fitting.
In this example, the Doppler velocity and Doppler width are obtained as $v_\mathrm{res}=31.7$ km s$^{-1}$ (indicated by the vertical green dotted line) and $\sigma_\mathrm{res}=14.6$ km s$^{-1}$, respectively.
The estimated uncertainties in $v_\mathrm{res}$ and $\sigma_\mathrm{res}$ in this example are 6.7 km s$^{-1}$ and 0.44 km s$^{-1}$, respectively.
The positive value of the Doppler velocity $v_\mathrm{res}$ is consistent with backward eruption of the prominence described in Section \ref{obs} (i.e., moving away from the Earth).
We applied the cloud model fitting to all pixels within the masked region at each time step. As a result, we obtained the temporal evolution of the spatial distribution of the fitting parameters (Figure \ref{03}).
We applied the same cloud model fitting procedure to the events on 2017 June 19 (Figure \ref{04}) and 2021 May 5 (Figure \ref{05}).

%thresh
%2.5e-5 for 2017 6/19
%3.5e-5 for other two cases

\subsubsection{Average and Width of Velocity Distribution}\label{AvgWidth}
To compare the spatially resolved velocity distribution with velocities from Sun-as-a-star data, we obtained the average and width of the velocity distribution.
The average of the velocity distribution $\langle v_\mathrm{res}\rangle$ is defined as

\begin{equation}\label{EqAvg}
    \langle v_\mathrm{res}\rangle=\frac{1}{N}\sum_{i=1}^{N}v_{\mathrm{res},i},
\end{equation}
where $N$ is the number of pixels within the masked region and $i$ is the index identifying each pixel.
$\langle v_\mathrm{res}\rangle$ is a representative quantity indicating the average motion of the prominence.

The width of Doppler velocity distribution is defined by using interquartile range of velocity distribution ($IQR$).
The $IQR$ is expressed in terms of the first and third quartiles ($Q_1$ and $Q_3$) of the velocity distribution as
\begin{equation}
    IQR=Q_3-Q_1.
\end{equation}
Here, the first and third quartiles ($Q_1$ and $Q_3$) correspond to the Doppler velocity values below which 25\% and 75\% of the data lie, respectively.
Thus, the $IQR$ represents the spread of the central 50\% of the Doppler velocity distribution.
Using $IQR$, we define the Doppler velocity distribution width $\Delta v_\mathrm{res}$ as
\begin{equation}\label{width:IQR}
    \Delta v_\mathrm{res}=\alpha\times IQR,
\end{equation}
where the scaling factor $\alpha$ is introduced to scale $\Delta v_\mathrm{res}$ to the standard deviation (STD). The value of $\alpha$ is set to $(2\sqrt{2}~\mathrm{erf}^{-1}(1/2))^{-1}\approx 0.74$, where $\mathrm{erf}^{-1}$ denotes the inverse error function.
If the velocity distribution follows a normal (Gaussian) distribution, $\alpha\times IQR$ with $\alpha=(2\sqrt{2}~\mathrm{erf}^{-1}(1/2))^{-1}$ is strictly equivalent to STD (see Appendix \ref{SigIQR}).
Although STD is a common statistical quantity for width of distribution of some parameter, it can be affected by tails of the velocity distribution arising from exceptionally large velocity components.
As a result, STD sometimes cannot reflect the overall trend of the velocity distribution width.
In contrast,  $\Delta v_\mathrm{res}$ based on $IQR$ (Equation \ref{width:IQR}) is relatively robust to the influence of the tails.
Thus, we adopted the $IQR$-based width in this study to trace the overall trend of the velocity distribution width.
Examples of the STD and $\Delta v_\mathrm{res}$ are indicated by the black dashed and dotted horizontal lines in Figure~\ref{03} (c-1), respectively. The results with STD are also given in Appendix \ref{Re:STD}.

In addition to the width of the velocity distribution, the Doppler width, $\sigma_\mathrm{res}$, at each spatial position in the cloud model (Equation~\ref{EqCh2:Opt}) is also expected to contribute to the Sun-as-a-star velocity width.
To evaluate the contribution of $\sigma_\mathrm{res}$, we calculated the root of the sum of the squares of $\Delta v_\mathrm{res}$ and $\langle\sigma_\mathrm{res}\rangle$: $\sqrt{\Delta v_\mathrm{res}^2+\langle\sigma_\mathrm{res}\rangle^2}$.
Here, $\langle \sigma_\mathrm{res} \rangle$ denotes the spatial average of $\sigma_\mathrm{res}$ over the prominence, defined in the same manner as in Equation \ref{EqAvg}.
The contribution of $\sigma_\mathrm{res}$ on the Sun-as-a-star velocity width is discussed in Section~\ref{dis:simple}.
The uncertainties in $\langle v_\mathrm{res}\rangle$, $\Delta v_\mathrm{res}$, and $\langle\sigma_\mathrm{res}\rangle$ are less than 10 km s$^{-1}$ for all three events throughout the periods of the cloud model fitting.

\subsection{Sun-as-a-star Parameters}

\subsubsection{Sun-as-a-star Analysis}\label{sub:SaaS}
In order to obtain the Sun-as-a-star spectra (i.e. spatially integrated spectra) of prominences, we used the method in \citet{OtsuETAL2022}.
The outline of this method is as follows: First, we integrated H$\alpha$ spectra over the integral region including the target phenomena.
The normalizations by continuum and quiet region data were performed to suppress fluctuations in the instrument and the Earth’s atmospheric variations. Second, we subtracted pre-event data from each integrated spectrum to extract the change in spectra due to the flare. Finally, we normalized the pre-event subtracted spectra by the full-disk integrated continuum and obtained Sun-as-a-star differenced H$\alpha$ spectra $\Delta S(t,\lambda)$ as a function of time $t$ and wavelengths $\lambda$.
For the event on 2022 July 31, we used the off-limb region within the field of view shown in Figure \ref{01} (b-1)–(b-3) and (c-1)–(c-3) as the integration region.
For the events on 2017 June 19 and 2021 May 5, we used the results of the Sun-as-a-star analyses presented in \citet{OtsuETAL2022}.
The uncertainties in the Sun-as-a-star intensity, estimated from the scatter in the continuum level following \citet{Namekata2024ApJ...961...23N}, are shown as error bars in panel (b) of Figures \ref{06}, \ref{07}, and \ref{08}.
    
\subsubsection{Gaussian Fitting}\label{SasVel}
We applied Gaussian fitting for the Sun-as-a-star spectra obtained in Section \ref{sub:SaaS}, as is commonly performed in analyses of stellar flares (Panels (b) of Figure \ref{06}, \ref{07}, and \ref{08}).
We note that most studies of stellar flares use a Voigt function, in addition to a Gaussian function, to fit flare-related components.
However, the Sun-as-a-star H$\alpha$ spectra presented in this study primarily contain contributions from erupting prominences, since the flare footpoints are occulted by the solar limb.
Therefore, we use only a Gaussian function to fit the Sun-as-a-star H$\alpha$ spectra.
The Gaussian function used in this study is given by:
% \begin{equation}\label{gauss}
%     \Delta S_\mathrm{Gauss}=a_0\times e^{-(\lambda-\lambda_0-\lambda_\mathrm{int})^2/(2\times(\Delta\lambda_\mathrm{int})^2)}+a_1,
% \end{equation}
\begin{equation}\label{gauss}
 \Delta S_\mathrm{Gauss}
= a_0 \times \exp\!\left[
-\frac{(\lambda-\lambda_0-\lambda_\mathrm{int})^2}{2\,(\Delta\lambda_\mathrm{int})^2}
\right]
+ a_1,
\end{equation}
where $a_0$, $\lambda_0$, $\lambda_\mathrm{int}$, $\Delta\lambda_\mathrm{int}$, $a_1$ are the amplitude, the wavelength of the H$\alpha$ line center, the Sun-as-a-star Doppler shift, the Sun-as-a-star wavelength width, and the constant term respectively.
Here, the subscript ``\textbf{int}'' denotes ``spatially \textbf{int}egrated''.
Although we fitted the differenced H$\alpha$ spectra of prominence eruptions, in which no enhancement is expected in the continuum, some cases showed a non-zero continuum level.
Such a non-zero continuum is likely caused by temporal changes in weather conditions.
To account for this, we introduced the constant term $a_1$ in Equation \ref{gauss}.
We find no significant correlation between $a_1$ and the velocity parameters.
We defined the Sun-as-a-star central velocity and the Sun-as-a-star velocity width as $v_\mathrm{int}=\lambda_\mathrm{int}/\lambda_0\times c$ and $\sigma_\mathrm{int}=\Delta\lambda_\mathrm{int}/\lambda_0\times c$, respectively.
$v_\mathrm{int}$ and $\sigma_\mathrm{int}$ are the primary parameters used in this study.
We do not focus on the amplitude $a_0$ in this study. However, we found that $a_0$ shows some correlation with the optical thickness. This suggests that Sun-as-a-star differenced H$\alpha$ spectra could potentially be used to estimate the masses of erupting prominences, as recently demonstrated for non-erupting filaments \citep{Xie2026ApJ..1008L..45X}.

\section{Results}\label{Sec:results}
%=========================================================
\subsection{Spatially Resolved Prominence Eruptions}
In this Section, we show the results of spatially resolved Doppler velocity distributions obtained by cloud model fitting.

%=============================

%=============================
\subsubsection{Doppler Velocity Distributions for the Event on 2022 July 31}\label{Dist:20220731}
Figure \ref{03} shows the histograms of Doppler velocity, the maps of Doppler velocity, and the maps of deviation velocity for the event on 2022 July 31.
Here, deviation velocity is defined as $v_\mathrm{res}-\langle v_\mathrm{res}\rangle$ meaning the deviation of the velocity from the spatially averaged velocity $\langle v_\mathrm{res}\rangle$ (Figure \ref{03} (a-3), (b-3), and (c-3)).
At 22:00 UT, although the prominence was not yet erupting, it had Doppler velocities of a few km s$^{-1}$ (Figure \ref{03} (a-1) and (a-2)).
This pre-eruption motion is clearer in the deviation velocity map (Figure \ref{03} (a-3)).
At 22:48 UT, the prominence was erupting and exhibited a redshifted Doppler velocity (backward eruption; Figure \ref{03}(b-1)–(b-2)).
On the other hand, at 22:48, the deviation velocity along the prominence showed separated blue- and redshifted components (Figure \ref{03} (b-3)).
While the redshifted component in the Doppler velocity map indicates that the prominence had an overall motion away from the Earth, the separated pattern in the deviation velocity map suggests the presence of internal motions such as untwisting/expanding motions superposed on this overall motion.
At 22:52 UT, the prominence was accelerated and typically exhibited higher absolute values of Doppler velocities (Figure \ref{03} (c-1)–(c-2)) compared with those at 22:48 UT.
The leading part of the prominence moved much faster than the rest of the structure in this phase.
Such fast component at the leading part of the prominence can be identified in the histogram as a component at 160 km s$^{-1}$ (Figure \ref{03}(c-1)).
At 22:52 UT, the deviation velocity continued to show a separated pattern of blue- and redshifted components (Figure \ref{03}(c-3)).

%==========================

%==========================

\subsubsection{Doppler Velocity Distributions for the Event on 2017 June 19}\label{Dist:20170619}
Figure \ref{04} is the same as Figure \ref{03} but for the event on 2017 June 19.
At 04:33 UT, the prominence exhibited a blueshifted velocity, indicating that it erupted while moving toward the Earth (Figure \ref{04}(a-1) and (a-2)).
At 04:37 UT, the prominence was still erupting but had decelerated overall and exhibited lower absolute Doppler velocities compared with those at 04:33 UT (Figure \ref{04}(b-1) and (b-2)).
During the erupting phase, the deviation velocity showed separated patterns of blue- and redshifted components (Figure \ref{04}(a-3) and (b-3)).
Similar to the event on 2022 July 31, these patterns suggest internal motions such as untwisting/expanding motions of the prominence.
After the eruption, some portions of the erupted prominence fell back onto the solar surface, and they were observed as redshifted components (Figure \ref{04} (c-1)–(c-2)).
% Even during the falling phase, a separated pattern of blue- and redshifted components can be seen in the residual-velocity map (Figure DD(c-3)).

\subsubsection{Doppler Velocity Distributions for the Event on 2021 May 5}\label{Dist:20210505}
Figure \ref{05} is the same as Figure \ref{03} but for the event on 2021 May 5.
In this event, the eruptions occurred in the two steps.
Figure \ref{05} (a-1)-(a-3) show the first eruption, and Figure (b-1)-(b-3) and (c-1)-(c-3) show the second eruption.
In both eruptions, plasmas erupted while moving toward the Earth showing blueshifted component.
As mentioned in Section \ref{obs}, the first eruption had a fast component with an absolute Doppler velocity exceeding 400 km s$^{-1}$.
Separated patterns of blue- and redshifted components can be confirmed in the both eruptions, suggesting internal motions such as untwisting/expanding motions of the prominence.
We note that some part of the erupted prominence in the second eruption fell back onto the solar surface, although they are not shown here. 

%=========================================================

%=========================================================
% \subsection{Sun-as-a-star prominence eruptions}
\subsection{Results of the Sun-as-a-star Analyses}
Here, we present the results of the Sun-as-a-star analyses of the H$\alpha$ spectra for the three events.
% The results for the events on 2017 June 19 and 2021 May 5 are shown again.
We also provide examples of Gaussian fitting applied to the Sun-as-a-star H$\alpha$ spectra.

%==================

%=================

\subsubsection{Sun-as-a-star H$\alpha$ Spectra for the Event on 2022 July 31}
Figure \ref{06} presents the results of the Sun-as-a-star analysis for the event on 2022 July 31.
Panel (a) of Figure \ref{06} shows the Sun-as-a-star differenced H$\alpha$ spectra ($\Delta S(t,\lambda)$) in the form of a dynamic spectrum.
We used post-eruption data, in which the prominence is absent, as the reference for the subtraction in the calculation of $\Delta S(t,\lambda)$.
Thus, the orange and purple colors correspond to Sun-as-a-star intensities that are emission and absorption, respectively, compared with  the post-eruption phase without the prominence.  
From $t=0$ to $40$ minutes measured from 22:00 UT on 2022 July 31, the emission near the H$\alpha$ center can be confirmed (Figuere \ref{06} (a)). This component, which shows no significant Doppler shift, corresponds to the pre-eruption prominence.
Around $t=40$ minutes, a redshifted component appear corresponding to the erupting prominence.
This redshifted component indicates that the prominence erupted while moving away from the Earth as described in Section \ref{Dist:20220731}.
% We note that although the prominence began to increase its height from around 22:35 UT ($t=35$ minutes), 
The acceleration of the prominence can be identified from the increasing Doppler velocity of this redshifted component.
The Doppler velocity reaches approximately 120 km s$^{-1}$, and the redshifted component becomes undetectable in the Sun-as-a-star H$\alpha$ spectra at around $t = 60$ minutes.
From $t = 65$ to $90$ minutes, emission can be confirmed again.
This post-eruption emission is attributed to activations of another prominence. Although this activation was likely triggered by the eruption of the target prominence, we do not focus on this feature in the present study.
Gaussian fitting was performed for the time interval between $t = 39.9$ and $56.9$ minutes, during which a clear Doppler shift is observed.
This time interval is indicated by the horizontal black arrow in Figure \ref{06} (a).
Since the intensity of the redshifted component after $t = 56.9$ minutes is too weak, we used data only up to $t = 56.9$ minutes.
Figure \ref{06} (b) shows the example of Gaussian fitting and the residuals at $t=47.9$ minutes from 22:00 UT on 2022 July 31 . 
The corresponding time is indicated by the vertical gray dotted line in Figure \ref{06} (a).
In this example, the Sun-as-a-star Doppler velocity $v_\mathrm{int}$ and velocity width $\sigma_\mathrm{int}$ are obtained as 40.2 km s$^{-1}$ and 20.8 km s$^{-1}$, respectively.
The estimated uncertainties in $v_\mathrm{int}$ and $\sigma_\mathrm{int}$ for this example are 0.51 km s$^{-1}$ and 0.52 km s$^{-1}$, respectively.
In all estimated cases, the uncertainties in $v_\mathrm{int}$ and $\sigma_\mathrm{int}$ are both less than 3 km s$^{-1}$.
The temporal evolution of the Sun-as-a-star spectra and the corresponding Gaussian fitting is shown in the online animation associated with Figure \ref{06}.

\subsubsection{Sun-as-a-star H$\alpha$ Spectra for the Event on 2017 June 19}
Figure \ref{07} is the same as Figure \ref{06}, but for the event on 2017 June 19. In Figure \ref{07}(a), a blueshifted emission first appears and then decelerates. The Doppler velocity subsequently changes its sign, transitioning from the blueshifted component to a redshifted component. These Doppler-shifted components in the Sun-as-a-star spectra are consistent with the overall motion of the prominence described in Section \ref{Dist:20170619} (see \citet{OtsuETAL2022} for details).
Gaussian fitting was performed for the time period between $t = 0.4$ and $31$ minutes measured from 4:30 UT on 2017 June 19, as indicated by the horizontal black arrow in Figure \ref{07} (a).
The H$\alpha$ spectra before $t = 0.4$ minutes cover only the wavelength range of H$\alpha \pm 3.0$ {\AA}, even though the spectral profile appears to extend beyond H$\alpha - 3.0$ {\AA}. This limited wavelength coverage can lead to an underestimation of the Sun-as-a-star line width. Therefore, we use only the data from $t = 0.4$ minutes onward.
Figure \ref{07} (b) shows the example of Gaussian fitting and the residuals at $t=7.5$ minutes from 04:30 UT on 2017 June 19. The corresponding time is indicated by the vertical gray dotted line in Figure \ref{07} (a).
In this example, the Sun-as-a-star Doppler velocity $v_\mathrm{int}$ and velocity width $\sigma_\mathrm{int}$ are obtained as $-49.6$ km s$^{-1}$ and 35.2 km s$^{-1}$, respectively.
The estimated uncertainties in $v_\mathrm{int}$ and $\sigma_\mathrm{int}$ for this example are 0.07 km s$^{-1}$ and 0.08 km s$^{-1}$, respectively.
In all estimated cases, the uncertainties in $v_\mathrm{int}$ and $\sigma_\mathrm{int}$ are both less than 9 km s$^{-1}$.
The temporal evolution of the Sun-as-a-star spectra and the corresponding Gaussian fitting is shown in the online animation associated with Figure \ref{07}.

\subsubsection{Sun-as-a-star H$\alpha$ Spectra for the Event on 2021 May 5}
Figure \ref{08} is the same as Figure \ref{06} but for the event on 2021 May 5.
In Figure \ref{08} (a), the blueshifted component of the first eruption first appears and it is accelerated to over $-400$ km s$^{-1}$.
At around $t=22$ minutes from 22:25 UT on 2021 May 5, the second blueshifted component appears corresponding to the second eruption.
This second eruption has the Doppler velocity up to $-200$ km $^{-1}$, which is significantly smaller than that of the first eruption.
Both blueshifted components from the first and second eruptions show deceleration.
In particular, the blueshifted component associated with the second eruption eventually switches to a redshifted component at $t=30$ minutes, reflecting the partial fallback of the erupted prominence.
These Doppler-shifted components in the Sun-as-a-star spectra are consistent with the overall motion of the prominence described in Section \ref{Dist:20210505}, as described in \citet{OtsuETAL2022}.
Gaussian fitting was performed for the time period between $t = 5$ and $49.8$ minutes, as indicated by the horizontal black arrow in Figure \ref{08} (a).
The H$\alpha$ spectra before $t = 5$ minutes are too faint for Gaussian fitting.
Therefore, we used data only from $t = 5$ minutes onward.
Figure \ref{08} (b) shows the example of Gaussian fitting and the residuals at $t=26.0$ minutes from 22:25 UT on 2021 May 5. The corresponding time is indicated by the vertical gray dotted line in Figure \ref{08} (a).
In this example, the Sun-as-a-star Doppler velocity $v_\mathrm{int}$ and velocity width $\sigma_\mathrm{int}$ are obtained as $-72.0$ km s$^{-1}$ and 60.3 km s$^{-1}$, respectively.
The estimated uncertainties in $v_\mathrm{int}$ and $\sigma_\mathrm{int}$ for this example are 0.78 km s$^{-1}$ and 0.86 km s$^{-1}$, respectively.
In this event, some cases during the early phase of the fast eruption ($t\approx5$–$10$ minutes after 22:25 UT) exhibit large uncertainties of up to approximately 100 km s$^{-1}$ in both $v_\mathrm{int}$ and $\sigma_\mathrm{int}$. This is likely due to deviations of the spectral profiles from a Gaussian shape. The limited wavelength coverage of SDDI can also contribute to these large uncertainties, as the observations during this phase may capture only the wings of the Sun-as-a-star spectral profiles.
The temporal evolution of the Sun-as-a-star spectra and the corresponding Gaussian fitting is shown in the online animation associated with Figure \ref{08}.
%=========================================================
%=========

%=========
\subsection{Comparison between Results of Spatially Resolved Cloud Model Fitting and Sun-as-a-star Analyses}
In this section, we present the results of comparisons between spatially resolved and Sun-as-a-star velocity parameters.

\subsubsection{Comparison between Average of Spatially Resolved Velocity and Sun-as-a-star Velocity}\label{comp:vel}
\begin{figure}[t!]
\centering
\includegraphics[width=10cm]{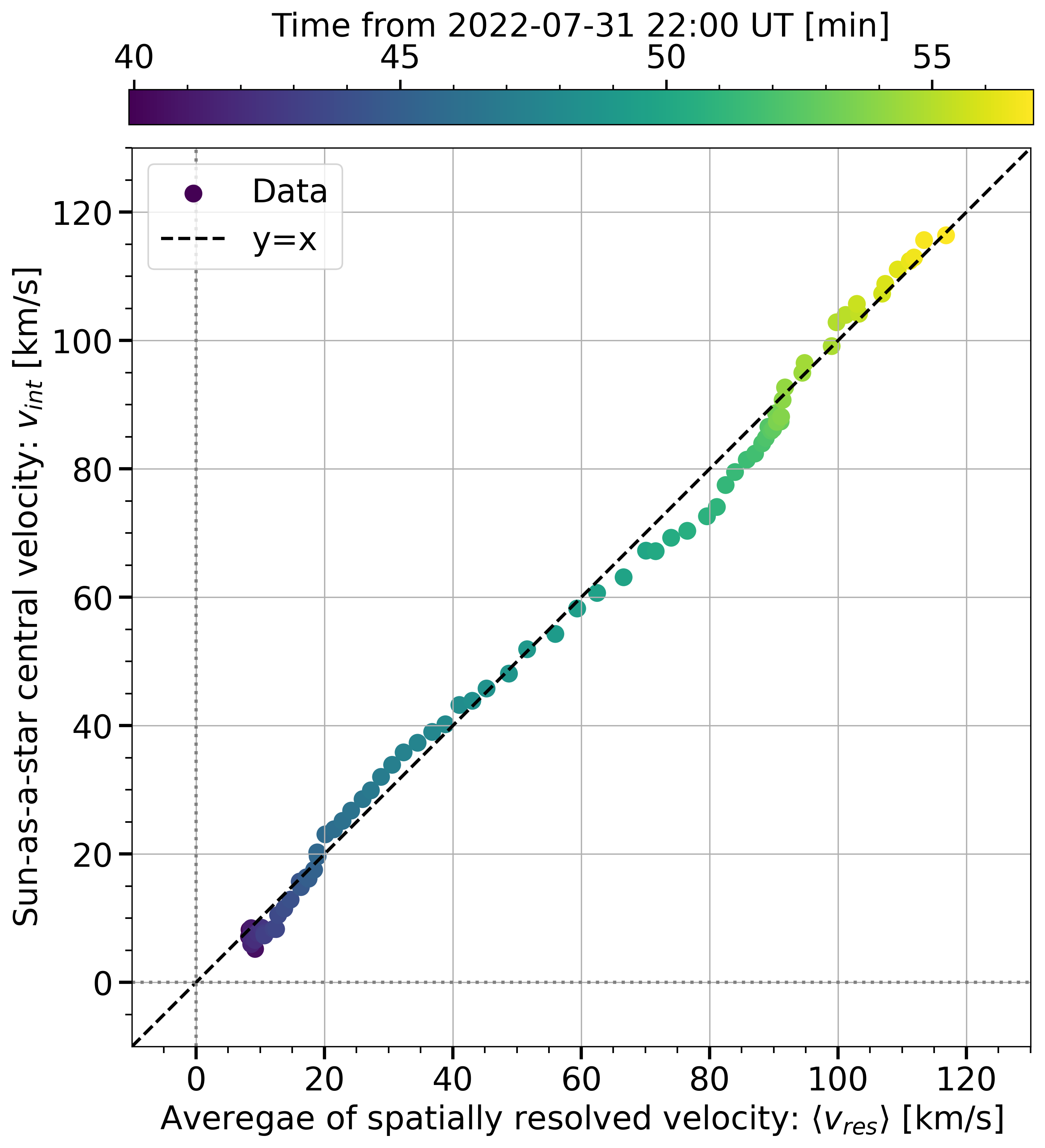}
\caption{Comparison between the average of the spatially resolved velocity ($\langle v_\mathrm{res} \rangle$) and the Sun-as-a-star Doppler velocity (Gaussian central velocity) ($v_\mathrm{int}$) for the event on 2022 July 31.
The colored points represent $\langle v_\mathrm{res} \rangle$ versus $v_\mathrm{int}$.
The color indicates the time from 22:00 UT on 2022 July 31, in units of minutes.
The black dashed line indicate the one-to-one ($y=x$) relation.
The gray vertical and horizontal dotted lines indicate $\langle v_\mathrm{res} \rangle=0$ km s$^{-1}$ and $v_\mathrm{int}=0$ km s$^{-1}$, respectively.
}
\label{09}
\end{figure}

\begin{figure}[t!]
\centering
\includegraphics[width=10cm]{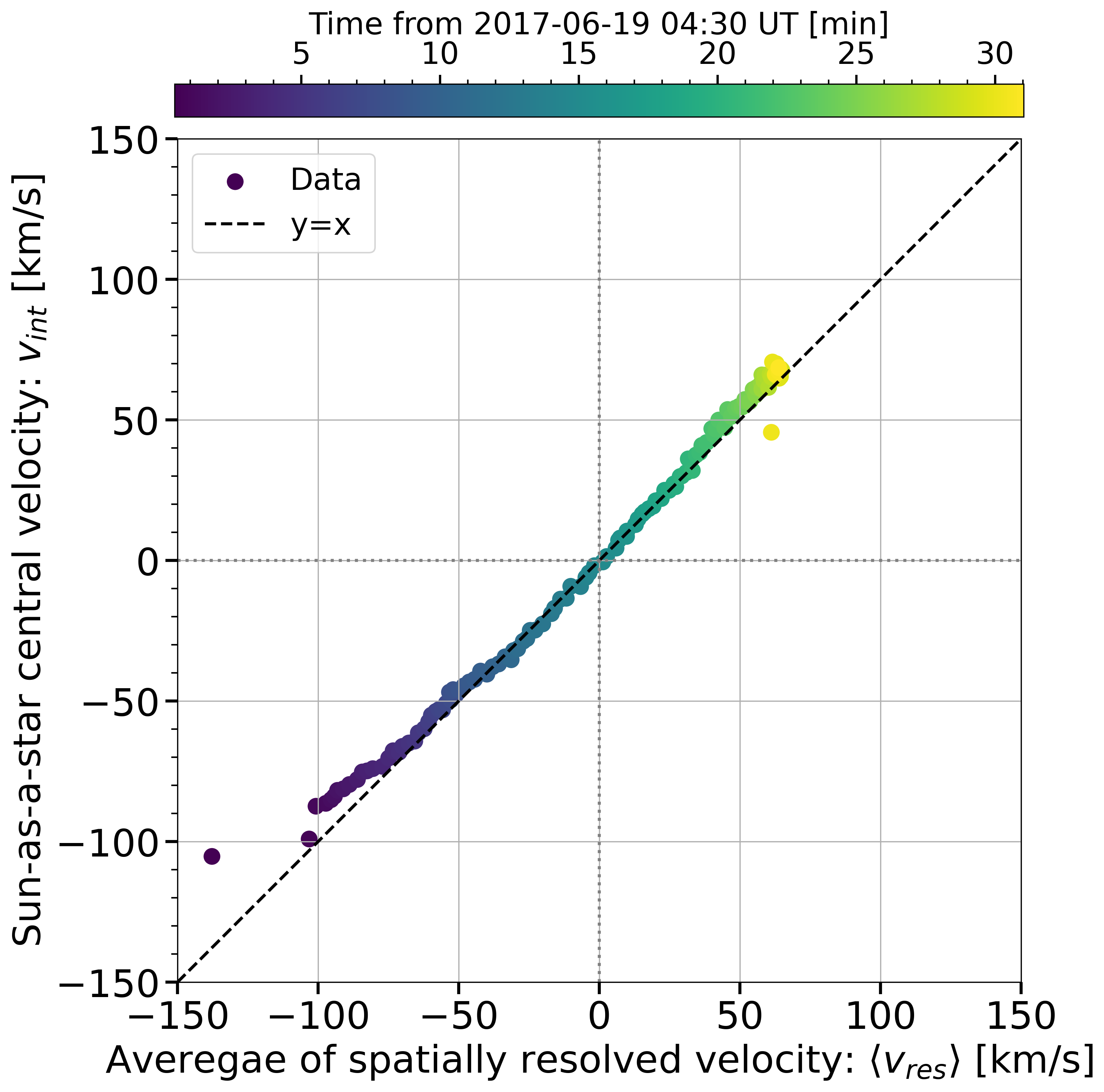}
\caption{Same as Figure \ref{09}, but for the event on 2017 June 19.}
\label{10}
\end{figure}

Here, we demonstrate the comparisons between average of the spatially resolved velocities ($\langle v_\mathrm{res}\rangle$; see Section \ref{AvgWidth}) and the Sun-as-a-star velocities ($v_\mathrm{int}$; see Section \ref{SasVel}).
Figure \ref{09} shows a comparison between $\langle v_\mathrm{res} \rangle$ and $v_\mathrm{int}$ for the event on 2022 July 31. 
The color indicates the time from 22:00 UT on 2022 July 31, in units of minutes.
As shown in Figure \ref{09}, there is a one-to-one correspondence between $\langle v_\mathrm{res} \rangle$ and $v_\mathrm{int}$.
Figure \ref{10} is the same as Figure \ref{09} but for the event on 2017 June 19.
The color indicates the time from 04:30 UT on 20217 June 19, in units of minutes.
We can also identify a one-to-one correspondence between $\langle v_\mathrm{res}\rangle$ and $v_\mathrm{int}$ for this event.
Figure \ref{11} is the same as Figure \ref{09} but for the event on 2021 May 5.
The color indicates the time from 22:25 UT on 2021 May 5, in units of minutes.
Uncertainties of 10 km s$^{-1}$ or greater are shown as error bars.
For the other event, uncertainties are smaller than 10 km s$^{-1}$.
Except for the early phase of the first eruption ($t=5$ to $10$ minutes), we can also identify a one-to-one correspondence between $\langle v_\mathrm{res}\rangle$ and $v_\mathrm{int}$ for this event.
During the early phase of the first eruption of the event on 2021 May 5, the blueshifted component in the Sun-as-a-star spectra significantly deviates from a Gaussian shape.
Consequently, $\langle v_\mathrm{res} \rangle$ and $v_\mathrm{int}$ do not show good agreement between $t = 5$ and $10$ minutes.

%======================

%====================
\subsubsection{Comparison between Width of Spatially Resolved Velocity Distribution and Sun-as-a-star Velocity Width}\label{comp:wid}
\begin{figure}[t!]
\centering
\includegraphics[width=14cm]{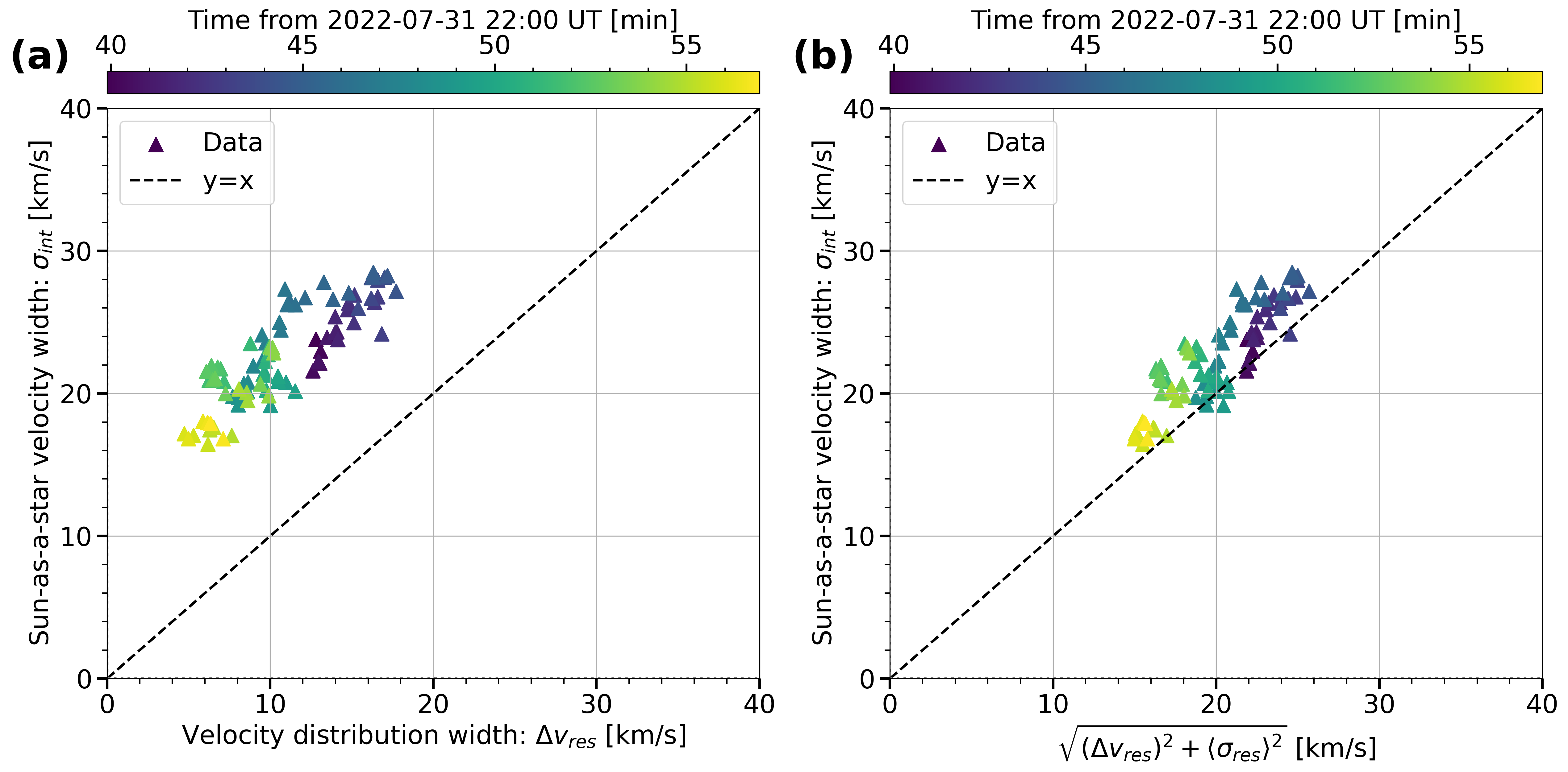}
\caption{
(a) Comparison between widths of the spatially resolved velocity distribution ($\Delta v_\mathrm{res}$) and Sun-as-a-star velocity widths ($\sigma_\mathrm{int}$).
The colored points represent $\Delta v_\mathrm{res}$ versus $\sigma_\mathrm{int}$.
The color indicates the time from 22:00 UT on 2022 July 31, in units of minutes.
The black dashed line indicate the one-to-one ($y=x$) relation.
(b) Same as panel (a), but for the comparison between $\sqrt{\Delta v_\mathrm{res}^2+\langle\sigma_\mathrm{res}\rangle^2}$ and $\sigma_\mathrm{int}$.
}
\label{12}
\end{figure}

Figure \ref{12} (a) shows the comparison between widths of the velocity distribution ($\Delta v_\mathrm{res}$; see Section \ref{AvgWidth}) and the Sun-as-a-star velocity widths ($\sigma_\mathrm{int}$; see Section \ref{SasVel}) for the event on 2022 July 31.
The color indicates the time from 22:00 UT on 2022 July 31, in units of minutes.
Although they show a positive correlation, $\sigma_\mathrm{int}$ is systematically larger than $\Delta v_\mathrm{res}$.
On the other hand, Figure \ref{12} (b) shows the comparison between $\sqrt{\Delta v_{res}^2+\langle\sigma_\mathrm{res}\rangle^2}$ (see Section \ref{AvgWidth}), in which the contribution from $\sigma_\mathrm{res}$ (Doppler width of each pixel) is considered, and $\sigma_\mathrm{int}$.
In contrast to the case of Figure \ref{12} (a), $\sqrt{\Delta v_{res}^2+\langle\sigma_\mathrm{res}\rangle^2}$ and $\sigma_\mathrm{int}$ roughly have a one-to-one relationship.

\begin{figure}[t!]
\centering
\includegraphics[width=14cm]{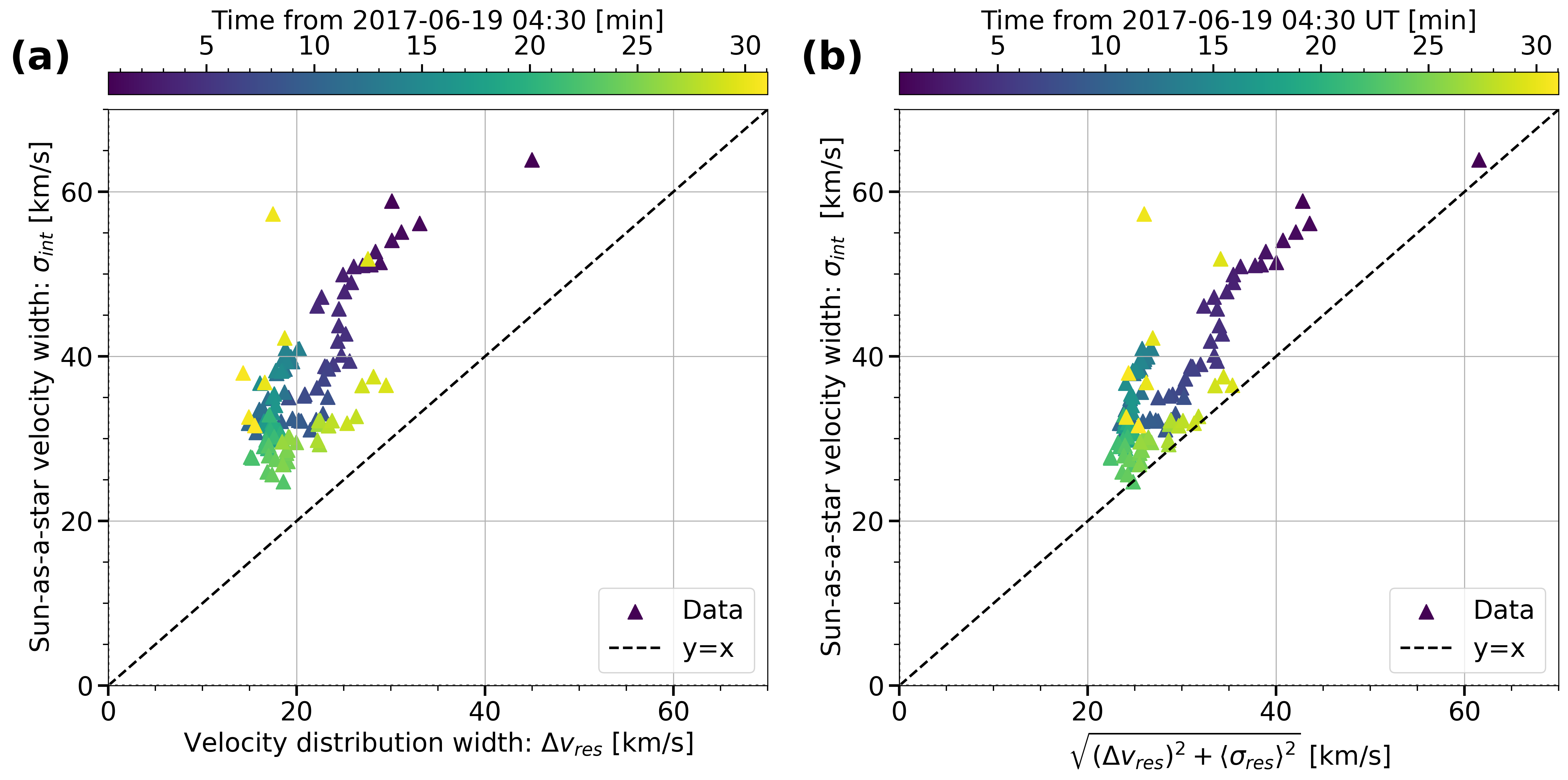}
\caption{Same as Figure \ref{12}, but for the event on 2017 June 19.}
\label{13}
\end{figure}

Figure \ref{13} is the same as Figure \ref{12}, but for the event on 2017 June 19.
The color indicates the time from 04:30 UT on 20217 June 19, in units of minutes.
In Figure \ref{13}(a), $\sigma_\mathrm{int}$ is systematically larger than $\Delta v_\mathrm{res}$, as was also found for the 2022 July 31 event.
On the other hand, the relationship between $\sqrt{\Delta v_\mathrm{res}^2 + \langle \sigma_\mathrm{res} \rangle^2}$ and $\sigma_\mathrm{int}$ is close to a one-to-one correspondence, although their difference during the eruptive phase ($t \approx 0$–10 minutes) remains non-negligible (Figure \ref{13}(b)).

\begin{figure}[t!]
\centering
\includegraphics[width=14cm]{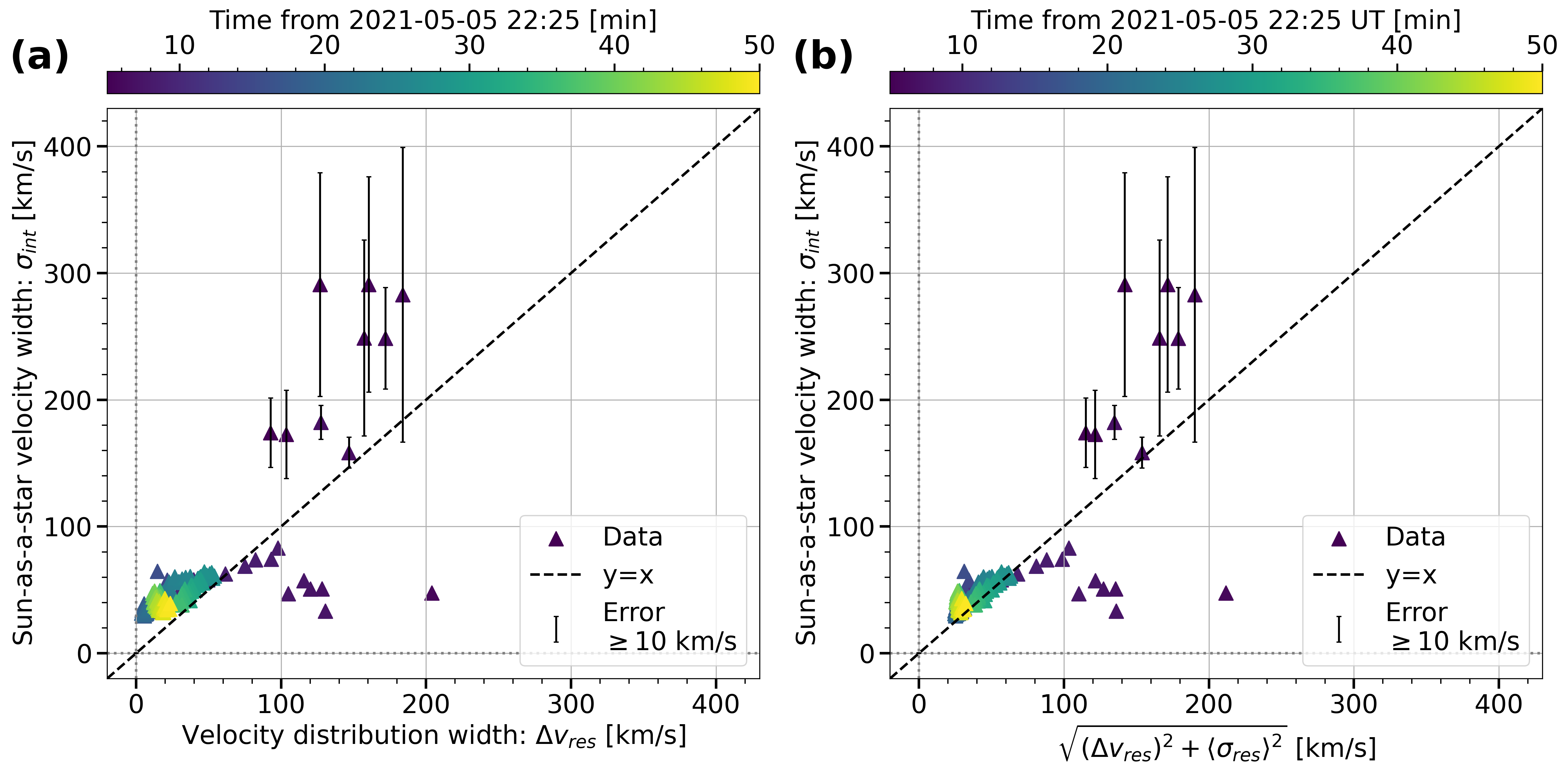}
\caption{Same as Figure \ref{12}, but for the event on 2021 May 5.
Errors equal to or larger than 10 km s$^{-1}$ are shown by the black solid lines.}
\label{14}
\end{figure}

Figure \ref{14} is the same as Figure \ref{12} but for the 2021 May 5 event.
The color indicates the time from 22:25 UT on 2021 May 5, in units of minutes.
Uncertainties of 10 km s$^{-1}$ or greater are shown as error bars.
For the other event, uncertainties are smaller than 10 km s$^{-1}$.
Except for the early phase of the first eruption ($t\approx5-10$ minutes), Figure \ref{14} shows the systematically larger $\sigma_\mathrm{int}$ than $\Delta v_\mathrm{res}$.
On the other hand, The values of $\sqrt{\Delta v_\mathrm{res}^2 + \langle \sigma_\mathrm{res} \rangle^2}$ and $\sigma_\mathrm{int}$ are generally in near one-to-one agreement (Figure \ref{14} (b)), except for the early phase of the first eruption ($t\approx5-10$ minutes).

\section{Discussion}\label{Sec:discussion}

\subsection{Comparison with the Ideal Case}\label{dis:simple}
\begin{figure}[t!]
\centering
\includegraphics[width=10cm]{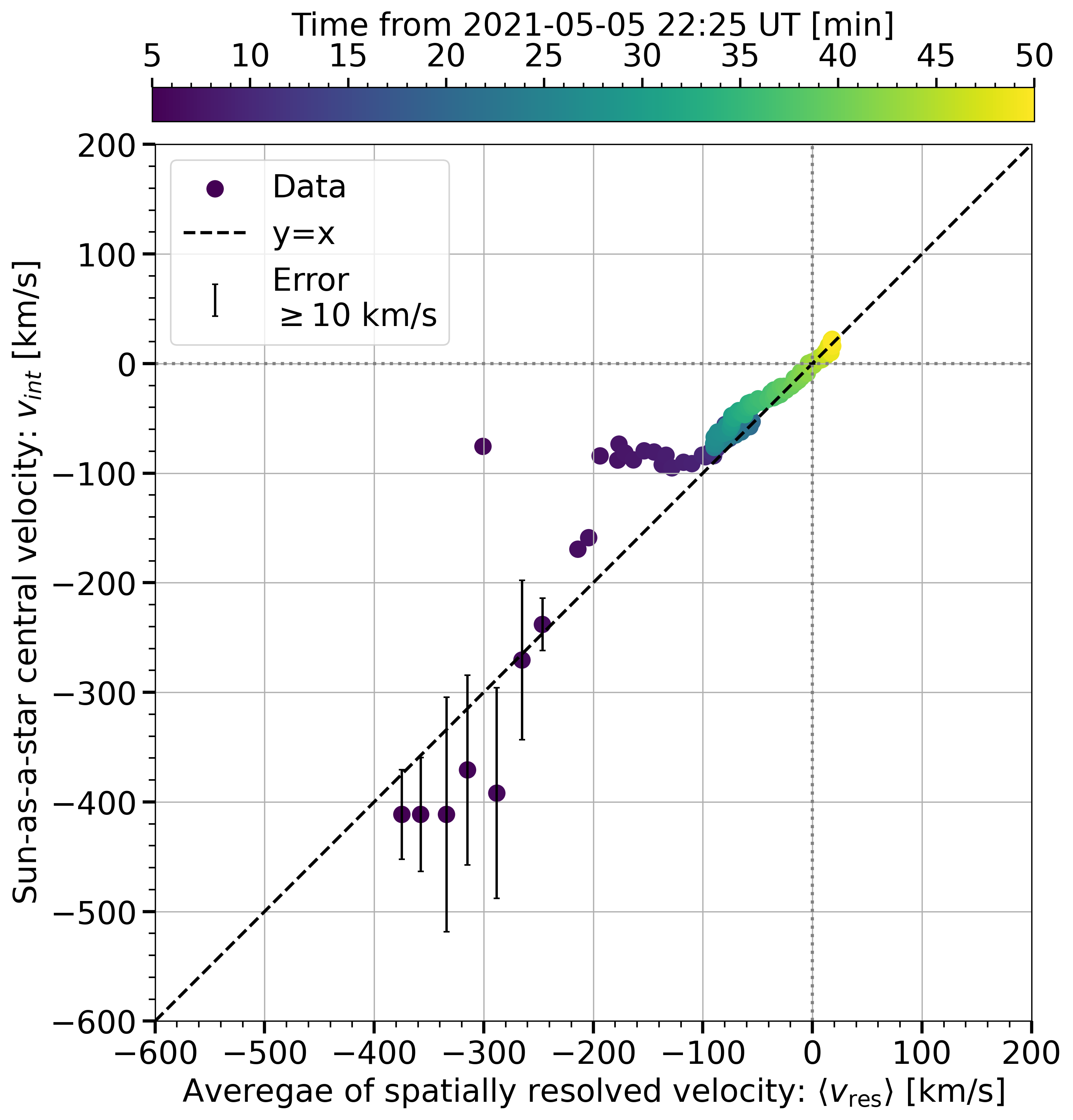}
\caption{Same as Figure \ref{09}, but for the event on 2021 May 5.
Errors equal to or larger than 10 km s$^{-1}$ are shown by the black solid lines.
}
\label{11}
\end{figure}

In Section \ref{comp:vel}, we compared the Sun-as-a-star velocity $v_\mathrm{int}$ with 
the average of the spatially resolved velocity distribution $\langle v_\mathrm{res}\rangle$.
As a result, $\langle v_\mathrm{res}\rangle$ and $v_\mathrm{int}$ showed a one-to-one correspondence for all three events, except during the fast eruption phase of the 2021 May 5 event ($t\approx5$ to $10$ minutes in Figure \ref{11}).
In Section \ref{comp:wid}, we compared the Sun-as-a-star velocity width ($\sigma_\mathrm{int}$) with the width of spatially resolved velocity distribution ($\Delta v_\mathrm{res}$) (Figure \ref{12} (a), Figure \ref{13} (a), and Figure \ref{14} (a)). 
However, for all three events, the values of $\sigma_\mathrm{int}$ are systematically larger than those of $\Delta v_\mathrm{res}$.
On the other hand, $\sqrt{\Delta v_\mathrm{res}^2+\langle\sigma_\mathrm{res}\rangle^2}$---in which the contribution of Doppler width $\sigma_\mathrm{res}$ is considered---and $\sigma_\mathrm{int}$ show an approximately one-to-one relationship, although there are some exceptional cases in the events on 2017 June 19 and 2021 May 5.
To qualitatively understand the agreement between $v_\mathrm{int}$ and $\langle v_\mathrm{res}\rangle$, as well as the agreement between $\sqrt{\Delta v_\mathrm{res}^2 + \langle\sigma_\mathrm{res}\rangle^2}$ and $\sigma_\mathrm{int}$, we consider a simple case in which the source function $\mathcal{S}$, optical thickness $\tau_0$, and Doppler velocity width $\sigma_\mathrm{res}$ are spatially uniform, while the Doppler velocity $v_\mathrm{res}$ varies from pixel to pixel.
In each time step of this case, the intensity at each location can be expressed as a function of the velocity $v = ((\lambda-\lambda_0) / \lambda_0)\times c$:

\begin{equation}\label{cloud:hom}
    I(v;v_\mathrm{res})=\mathcal{S}\times\left(1-\exp\left[-\tau_0\times\exp\left[-\frac{(v-v_\mathrm{res})^2}{2\langle\sigma_\mathrm{res}\rangle^2}\right]\right]\right),
\end{equation}
where $I$ is normalized by the full-disk integrated continuum near the H$\alpha$ line, and $v_\mathrm{res}$ depends on the spatial location $(x, y)$, i.e., $v_\mathrm{res} = v_\mathrm{res}(x, y)$.
We use the notation $\langle\sigma_\mathrm{res}\rangle$ instead of $\sigma_\mathrm{res}$ (Since $\sigma_\mathrm{res}$ is assumed to be spatially uniform, $\langle\sigma_\mathrm{res}\rangle=\sigma_\mathrm{res}$).
Here, we further make the following two assumption:

\begin{itemize}
    \item [(i)] The spatially resolved velocity follows normal (Gaussian) distribution with the average of $\langle v_\mathrm{res}\rangle$ and the width of $\Delta v_\mathrm{res}$.

    \item [(ii)] The prominence is optically thin ($\tau_0$ is small).
\end{itemize}
From the assumption (i), the distribution function of the spatially resolved Doppler velocity ($f(v_\mathrm{res})$) can be written with a Gaussian function as: 

\begin{equation}
    f(v_\mathrm{res})=\frac{A}{\sqrt{2\pi\Delta v_\mathrm{res}^2}} \exp\left[-\frac{(v_\mathrm{res}-\langle v_\mathrm{res}\rangle)^2}{2(\Delta v_\mathrm{res})^2}\right],
\end{equation}
where $A$ is the area of the prominence, and $f(v_\mathrm{res})$ is defined such that it satisfies $\int f(v_\mathrm{res})~\mathrm{d}v_\mathrm{res}=A$.
Since $A=\int_A~\mathrm{d}x\mathrm{d}y$ ($\int_A$ means integration over the prominence area $A$), the differential area element ($\mathrm{d}x\mathrm{d}y$) can be expressed as $\mathrm{d}x\mathrm{d}y=f(v_\mathrm{res})~\mathrm{d}v_\mathrm{res}$.
Therefore, the Sun-as-a-star H$\alpha$ spectrum ($\Delta S=\int_A I~\mathrm{d}x\mathrm{d}y$) can be rewritten as the integration with respect to the $v_\mathrm{res}$ (convolution of $I$ and $f$),

\begin{equation}\label{eq08}
    \Delta S=\int I(v; v_\mathrm{res})\times f(v_\mathrm{res})~\mathrm{d}v_\mathrm{res}.
\end{equation}

To evaluate the integral in Equation \ref{eq08}, we expand $I(v; v_\mathrm{res})$ in Equation \ref{cloud:hom} as a series in the optical thickness $\tau_0$:

\begin{equation}\label{eq09}
    I(v; v_\mathrm{res})=\mathcal{S}\times\sum_{n=1}^{\infty}\frac{(-1)^{n+1}}{n!}(\tau_0)^n \exp\left[{-\frac{(v-v_\mathrm{res})^2}{(2\langle\sigma_\mathrm{res}\rangle^2/n)}}\right].
\end{equation}
From Equation \ref{eq09}, Equation \ref{eq08} can be rewritten as the series of the convolutions between two gaussian functions. As a result of some calculations, we obtain:

\begin{equation}\label{eq10}
    \Delta S=\mathcal{S}A\times\sum_{n=1}^{\infty}\frac{(-1)^{n+1}}{n!}(\tau_0)^{n}\sqrt{\frac{\langle\sigma_\mathrm{res}\rangle^2}{n\Delta v_\mathrm{res}^2+\langle\sigma_\mathrm{res}\rangle^2}}\exp\left[-\frac{(v-\langle v_\mathrm{res}\rangle)^2}{(2(\Delta v_\mathrm{res}^2+\langle\sigma_\mathrm{res}\rangle^2/n))}\right].
\end{equation}
From the assumption (ii) ($\tau_0$ is small), Equation \ref{eq10} can be approximated as:
\begin{equation}\label{eq:final}
    \Delta S \approx \mathcal{S}A\tau_{0}\sqrt{\frac{\langle\sigma_\mathrm{res}\rangle^2}{\Delta v_\mathrm{res}^2+\langle\sigma_\mathrm{res}\rangle^2}}\exp\left[-\frac{(v-\langle v_\mathrm{res}\rangle)^2}{2(\Delta v_\mathrm{res}^2+\langle\sigma_\mathrm{res}\rangle^2)}\right].
\end{equation}
Therefore, the Sun-as-a-star velocity $v_\mathrm{int}$ and the Sun-as-a-star width $\sigma_\mathrm{int}$ are equal to $\langle v_\mathrm{res}\rangle$ and $\sqrt{\Delta v_\mathrm{res}^2+\langle\sigma_\mathrm{res}\rangle^2}$, respectively, in this ideal case.
The assumptions required for these relationships, namely (i) a normal distribution of $v_\mathrm{res}$ and (ii) optically thin conditions, are not fully satisfied in real prominences.
However, the above discussion based on convolution of $I$ and $f$ provides an essential explanation for the agreement between $v_\mathrm{int}$ and $\langle v_\mathrm{res} \rangle$, as well as that between $\sigma_\mathrm{int}$ and $\sqrt{\Delta v_\mathrm{res}^{2} + \langle \sigma_\mathrm{res} \rangle^{2}}$, in terms of the convolution of $I$ with $f$.
Conversely, the relationships of $v_\mathrm{int}=\langle v_\mathrm{res}\rangle$ and $\sigma_\mathrm{int}=\sqrt{\Delta v_\mathrm{res}^2+\langle\sigma_\mathrm{res}\rangle^2}$ can break down if either assumption (i) or (ii) is severely violated.
When assumption (i) breaks down, the Sun-as-a-star spectra $\Delta S$ deviate from a Gaussian function.
As for the event on 2021 May 5, the velocity distribution strongly deviated from a normal distribution in the phase of the fast eruption ($t \approx 5-10$ minutes from 22:25 UT on 2021 May 5).
During this phase, the Sun-as-a-star H$\alpha$ spectra cannot be well fitted with a Gaussian function.
As a result, the relationships $v_\mathrm{int} = \langle v_\mathrm{res}\rangle$ and $\sigma_\mathrm{int} = \sqrt{\Delta v_\mathrm{res}^{2} + \langle\sigma_\mathrm{res}\rangle^{2}}$ broke down during $t \approx 5-10$ minutes, as shown in Figures \ref{11} and \ref{14}.
When assumption (ii) breaks down, optical thickness also contributes to the width of the Sun-as-a-star H$\alpha$ spectra.
As for the 2017 June 19 event, the spatially average of the optical thickness derived from cloud model fitting is larger than 10 during the early phase of the eruption ($t\approx0-10$ minutes from 2017 June 19 4:30 UT).
During this phase, some parts of the erupting prominence exhibited double peaks in their H$\alpha$ spectra.
Such double peaks may be caused by unresolved materials with different velocities within a pixel of SDDI and/or by variations in the source function along the line of sight.
When H$\alpha$ spectra with double peaks are fitted using a single slab cloud model, the optical thickness tends to be overestimated.
Therefore, the large value of the average optical thickness in the 2017 June 19 event may also be influenced by such double peaks.
Corresponding to such large optical thickness, the Sun-as-a-star width $\sigma_\mathrm{int}$ is systematically larger than $\sqrt{\Delta v_\mathrm{res}^{2} + \langle \sigma_\mathrm{res} \rangle^{2}}$, which does not include the broadening effect due to optical thickness, during $t \approx 0–10$ minutes in Figure \ref{13}.
In contrast to the Sun-as-a-star velocity width, the Sun-as-a-star velocity $v_\mathrm{int}$ does not strongly deviate from $\langle v_\mathrm{res}\rangle$ during the phase of large optical thickness ($t \approx 0–10$ minutes in Figure \ref{10}).
Since Equation \ref{eq10} is symmetric with respect to $\langle v_\mathrm{res}\rangle$, $v_\mathrm{int}$ is approximately equal to $\langle v_\mathrm{res}\rangle$ when the observed profile is fitted with a Gaussian function, even for large optical thickness.
In deriving Equation \ref{eq:final}, we assumed that all cloud model parameters, except for $v_\mathrm{res}$, are homogeneous, although this assumption is also not strictly valid in real observations. Such inhomogeneities are likely responsible for the slight discrepancies confirmed overall between $v_\mathrm{int}$ and $\langle v_\mathrm{res} \rangle$, as well as between $\sigma_\mathrm{int}$ and $\sqrt{\Delta v_\mathrm{res}^{2} + \langle \sigma_\mathrm{res} \rangle^{2}}$.

\subsection{The Meaning of the Sun-as-a-star Velocity $v_\mathrm{int}$}\label{dis:vel}
As a general trend, the Sun-as-a-star (spatially integrated) velocity $v_\mathrm{int}$ has one-to-one correspondence with average of spatially resolved velocity $\langle v_\mathrm{res}\rangle$, except when the velocity distribution strongly deviates from a normal distribution.
Therefore, our results indicate that $v_\mathrm{int}$---which is obtained as the central velocity of a Gaussian function---can be interpreted as the average motion of the prominences, since $\langle v_\mathrm{res}\rangle$ represents the overall bulk motion of the prominence.
Many previous studies have shown that most prominence eruptions are associated with CMEs \citep[e.g.,][]{Gopalswamy2003ApJ...586..562G}.
In the context of stellar flare studies, stellar CMEs are thought to influence the environments of exoplanets orbiting their host stars.
Therefore, clarifying the relationship between stellar prominence eruptions and CMEs is critical not only for stellar physics but also for advancing our understanding of exoplanets.
In the present study, we showed that the bulk motions of prominence eruptions can be traced by the central velocity ($v_\mathrm{int}$) obtained from Gaussian fitting of spatially integrated H$\alpha$ spectra.
In addition, according to LASCO/C2 observations, all three events analyzed here were associated with CMEs.
Therefore, the next question is: how does $v_\mathrm{int}$ relate to the velocity of the CME?
For the event on 2022 July 31, the corresponding CME appeared in LASCO/C2 at 23:12 UT on 2022 July 31 ($t=72$ minutes from 22:00 UT on 2022 July 31).
We estimated the constant plane-of-sky velocity of the CME core to be approximately 300 km s$^{-1}$ using LASCO/C2 and C3 images, whereas the leading edge of the CME has the constant plane-of-sky velocity of  1122 km s$^{-1}$ according to the LASCO CME catalog \citep{Yashiro2004JGRA..109.7105Y}\footnote{\url{https://cdaw.gsfc.nasa.gov/CME_list/UNIVERSAL_ver2/2022_07/htpng/20220731.231210.p055g.htp.html}}.
On the other hand, $v_\mathrm{int}$ for the prominence showed clear acceleration, indicating that the bulk of the prominence was accelerated.
The constant acceleration derived from the temporal development of $v_\mathrm{int}$ is approximately 9.3 km s$^{-1}$ minutes$^{-1}$ ($=155$ m s$^{-2}$).
$v_\mathrm{int}$ is approximately 115 km s$^{-1}$ at 22:56 UT on 2022 July 31 ($t=56$ minutes from 22:00 UT), when the erupting prominence becomes almost undetectable in H$\alpha$.
% We note that the plane-of-sky velocity of the prominence was also in the order of 100 km s$^{-1}$ at 22:56 UT. 
We assume that the prominence continues to accelerate at a constant rate from 22:56 UT to 23:12 UT (16 minutes), although the prominence is almost invisible in H$\alpha$ after 22:56 UT.
Under this assumption, $v_\mathrm{int}$ of the prominence is expected to reach $115+9.3\times16\approx264$ km s$^{-1}$ at 23:12 UT (appearance timing of the CME in LASCO/C2).
This accelerated velocity of the prominence is roughly consistent with the CME core velocity (300 km s$^{-1}$), whereas it is much smaller than the linear speed of the CME leading edge (1122 km s$^{-1}$).
Therefore, in the case of the event on 2022 July 31, $v_\mathrm{int}$ of the prominence is likely to be directly related to the velocity of the CME core.
For a more quantitative comparison, the line-of-sight velocity of the CME core is required.
During the later phase of the eruption, the signal of erupting prominences becomes almost invisible in Sun-as-a-star H$\alpha$ spectra as mentioned above.
To trace prominences over longer timescales, simultaneous observations in H$\alpha$ and at other wavelengths, such as EUV or FUV, will be helpful \citep[e.g.,][]{Otsu2024ApJ...964...75O, Liu2025ApJ...993..126L}.

In contrast to the event on 2022 July 31, $v_\mathrm{int}$ of the events on 2017 June 19 and 2021 May 5 exhibited deceleration. We note that the 2017 June 19 and 2021 May 5 events erupted with blueshifted velocity.
Thus, the increasing $v_\mathrm{int}$ (toward the redshifted velocity) in theses two events corresponds to deceleration. Nevertheless, these two events were also associated with the CMEs.
This implies that, for these two events, $v_\mathrm{int}$ cannot be used to directly trace the motion of the CME core.
To understand connection between prominences showing decelerating $v_\mathrm{int}$ with CMEs, further investigation using (magneto-) hydrodynamic simulations will be valuable.
Recently, \citet{Ikuta2024ApJ...963...50I} performed pseudo-two-dimensional (magneto-) hydrodynamic simulations of solar and stellar filament eruptions.
They showed that an expanding loop can escape from the solar surface even when the overall structure of the erupting filament is decelerating.
In the cases of the events on 2017 June 19 and 2021 May 5 in this study,
expanding loops unobserved in H$\alpha$ are thought to escape from the solar surface and develop into the CMEs.
The result of a numerical simulation for the event on 2017 June 9 based on the same method as \citet{Ikuta2024ApJ...963...50I} will be presented in Ikuta et al. (in preparation).

\subsection{The Meaning of the Sun-as-a-star Velocity Width $\sigma_\mathrm{int}$}\label{dis:width}
As a general trend, the Sun-as-a-star (spatially integrated) velocity width $\sigma_\mathrm{int}$ has one-to-one correspondence with $\sqrt{\Delta v_\mathrm{res}^2+\langle\sigma_\mathrm{res}\rangle^2}$, except when the velocity distribution strongly deviates from a normal distribution or when the plasma is optically thick. 
% Although it is important to investigate these two exceptional cases in more detail,
% the general correspondence is meaningful for the investigation of the meaning of $\sigma_\mathbf{int}$.
In this section, we decompose $\sqrt{\Delta v_\mathrm{res}^2+\langle\sigma_\mathrm{res}\rangle^2}$ for a more detailed interpretation of $\sigma_\mathrm{int}$.
$\sqrt{\Delta v_\mathrm{res}^2 + \langle \sigma_\mathrm{res} \rangle^2}$ represents the combined effect of the velocity distribution width ($\Delta v_\mathrm{res}$) and the Doppler width ($\langle \sigma_\mathrm{res} \rangle$).
The Doppler width $\sigma_\mathrm{res}$ can be expressed as a combination of the thermal Doppler width and the microturbulent velocity width.
The typical temperature of prominences is $10^4$ K, and the corresponding thermal width for hydrogen atoms is about 13 km s$^{-1}$.
Although the microturbulent velocity varies from event to event, it is typically on the order of a few tens of km s$^{-1}$ in solar erupting plasma.
Therefore, the typical value of $\sigma_\mathrm{res}$ is also on the order of $10$ km s$^{-1}$, which is consistent with the results of this study and previous studies \citep[e.g.,][]{Sakaue2018PASJ...70...99S}.
On the other hand, the width of the velocity distribution ($\Delta v_\mathrm{res}$) also varies from event to event. For the event on 2022 July 31, $\Delta v_\mathrm{res}$ ranges from 5 to 20 km s$^{-1}$. For the event on 2017 June 19, it ranges from 10 to 50 km s$^{-1}$. For the event on 2021 May 5, $\Delta v_\mathrm{res}$ is in the range of 5–50 km s$^{-1}$, except during the fast eruption phase ($t = 5$–10 minutes).
In stellar cases, recent observations have revealed a Gaussian velocity width of about 300 km s$^{-1}$ for the Doppler-shifted component in H$\alpha$ spectra \citep[][]{Namekata2024ApJ...961...23N}.
Since this width is much larger than the typical Doppler width caused by thermal motions and microturbulence in the solar case ($\sigma_\mathrm{res}\approx10$ km s$^{-1}$), the authors proposed that such large width in the stellar case originates from the wide width of the velocity distribution of the erupting stellar prominence ($\Delta v_\mathrm{res} \gg \langle \sigma_\mathrm{res} \rangle$).
The good agreement between $\sigma_\mathrm{int}$ and $\sqrt{\Delta v_\mathrm{res}^2 + \langle \sigma_\mathrm{res} \rangle^2}$ found in this study strongly supports the suggestion by \citet{Namekata2024ApJ...961...23N}. This is because $\sigma_\mathrm{int} \approx \sqrt{\Delta v_\mathrm{res}^2 + \langle \sigma_\mathrm{res} \rangle^2} \approx \Delta v_\mathrm{int}$ holds in the regime where $\Delta v_\mathrm{res} \gg \langle \sigma_\mathrm{res} \rangle$.
However, the value of microturbulent velocity in the stellar case must be carefully considered.
Although the thermal Doppler width of a prominence with a temperature of $10^4$ K is fixed at about 10 km s$^{-1}$, it remains unclear how large the microturbulent velocity of a stellar (erupting) prominence can be.
We also note that the optical thickness of a stellar prominence is a effective factor, because an excessively large optical thickness breaks the relation $\sigma_\mathrm{int}=\sqrt{\Delta v_\mathrm{res}^2+\langle\sigma_\mathrm{res}\rangle^2}$.
To better constrain the microturbulent velocity and optical thickness in stellar cases, it is essential to both observationally investigate these quantities in solar prominence eruptions and theoretically model the relevant processes, enabling their extension to stellar environments.
In this paper, we focus exclusively on H$\alpha$. However, observations at other wavelengths may help constrain the microturbulent velocity. For example, higher-order Balmer lines such as H$\beta$ and H$\gamma$ are generally more optically thin than H$\alpha$, which may provide better constraints on the relation between $\sigma_\mathrm{int}$ and $\sqrt{\Delta v_\mathrm{res}^2+\langle\sigma_\mathrm{res}\rangle^2}$. In addition, combining multiple atomic species, such as hydrogen, helium, and calcium, may be useful for separating the thermal and microturbulent contributions to the Doppler width. Different atomic species have different masses and therefore different thermal Doppler widths. Assuming that the microturbulent velocity is the same for different atomic species, the thermal and microturbulent contributions can be separated \citep[e.g.][]{Hashimoto2023PASJ...75..913H}.
Furthermore, observations of multiple lines formed over a range of temperatures may also help decouple the thermal and microturbulent contributions to the Doppler width. For example, by observing erupting prominences in various temperature lines in the FUV and EUV, and assuming that the microturbulent velocity is similar across different temperature ranges, we may be able to separate the thermal and microturbulent contributions. For this purpose, it will be important to perform Sun-as-a-star analyses of erupting prominences using spatially resolved FUV and/or EUV spectroscopic observations from the Interface Region Imaging Spectrograph \citep[IRIS;][]{DePontieu2014SoPh..289.2733D}, the Multi-slit Solar Explorer \citep[MUSE;][]{DePontieu2020ApJ...888....3D}, and the High Throughput EUV Solar Telescope \citep[SOLAR-C/EUVST;][]{Shimizu2019SPIE11118E..07S}.

Lastly, we discuss the physical origin of the width of the velocity distribution $\Delta v_\mathrm{res}$.
In panels (a-3), (b-3), and (c-3) of Figures \ref{03} to \ref{05}, we showed the spatial maps of the deviation velocities $v_\mathrm{res}-\langle v_\mathrm{res}\rangle$.
% Since $v_\mathrm{res}-\langle v_\mathrm{res}\rangle$ represents the deviation of the velocity from its average, such pattern is the key to understanding the origin of the width of the velocity distribution $\Delta v_\mathrm{res}$.
The spatially resolved Doppler velocity can be expressed as $v_\mathrm{res} = \langle v_\mathrm{res} \rangle + (v_\mathrm{res}-\langle v_\mathrm{res} \rangle)$, allowing us to interpret prominence motions as a superposition of the bulk motion of the prominence ($\langle v_\mathrm{res} \rangle$) and internal motions represented by $v_\mathrm{res}-\langle v_\mathrm{res} \rangle$.
Since $v_\mathrm{res}-\langle v_\mathrm{res}\rangle$ represents the deviation of the velocity from its average, the pattern in the maps of $v_\mathrm{res}-\langle v_\mathrm{res}\rangle$ is key to understanding the origin of the width of the velocity distribution $\Delta v_\mathrm{res}$.
In our results, we found that the deviation velocity ($v_\mathrm{res}-\langle v_\mathrm{res}\rangle$) exhibits the separated blue- and redshifted pattern.
One possible origin of such separated patterns is the untwisting motion of erupting prominences, which can account for the oppositely directed Doppler velocities, assuming that a rotation axis exists at their boundary.
Furthermore, in all three events, $\Delta v_\mathrm{res}$ decreases with time (panels (b) in Figures \ref{12}, \ref{13}, and \ref{14}), which may reflect a gradual slowing of the untwisting motion.
Similar separated patterns suggesting untwisting motions have often been reported in previous studies of solar plasma eruptions \citep[e.g.,][]{Kurokawa1987SoPh..108..251K,Pike1998SoPh..182..333P,Cheung2015ApJ...801...83C}.
\citet{Kurokawa1987SoPh..108..251K} observed the eruption of a helically twisted filament associated with the X13 flare on 1984 April 25.
From the H$\alpha$ spectroscopic data of the erupting filament, the authors found the separated blue- and redshifted pattern and they also proposed that this pattern indicates untwisting motions of the erupting filament.
They estimated the maximum velocity of the rotational motion to be about 50 km s$^{-1}$, which is consistent with the order of magnitude of the maximum values of $\Delta v_\mathrm{res}$ in this study (20, 50, and 50 km s$^{-1}$ for the events on 2022 July 31, 2017 June 19, and 2021 May 5, respectively).
Another possible origin of the separated pattern in $v_\mathrm{res}-\langle v_\mathrm{res} \rangle$ is the expanding motion of the erupting prominence, which can produce a bidirectional signature of blue- and redshifts.
The expansion scenario has already been proposed as a possible origin of the broad Gaussian widths observed in stellar spectra \citep{Namekata2024ApJ...961...23N}.
In practice, $v_\mathrm{res} - \langle v_\mathrm{res} \rangle$, i.e., $\Delta v_\mathrm{res}$, is likely a superposition of contributions from both untwisting and expanding motions. For further investigation of the internal motions of erupting prominences and filaments, it is critical to compare them with their pre-eruption structures. To this end, morphological analysis alone is insufficient, and constraining the magnetic fields of prominences and filaments through polarimetric observations is highly valuable \citep[e.g.,][]{Yamasaki2023PASJ...75..660Y,Asai2023BAAS...55c.020A}.

\section{Conclusions}\label{Sec:Conclusions}
In this paper, using solar data, we investigated the meaning of the central velocity ($v_\mathrm{int}$) and velocity width ($\sigma_\mathrm{int}$) obtained from Gaussian fitting, which is commonly used to analyze probable signatures of stellar prominence eruptions in H$\alpha$ spectra.
We derived spatially resolved velocity parameters of solar prominence eruptions through cloud model fitting and compared their representative values (mean: $\langle v_\mathrm{res} \rangle$, and distribution width: $\Delta v_\mathrm{res}$) with $v_\mathrm{int}$ and $\sigma_\mathrm{int}$.
As a result, we found that the Sun-as-a-star velocity (Gaussian central velocity) $v_\mathrm{int}$ is approximately equal to the average of the spatially resolved velocity, $\langle v_\mathrm{res}\rangle$.
We also found that the Sun-as-a-star velocity width (Gaussian velocity width) $\sigma_\mathrm{int}$ is approximately equal to $\sqrt{\Delta v_\mathrm{res}^2+\langle\sigma_\mathrm{res}\rangle^2}$, where $\Delta v_\mathrm{res}$ and $\langle\sigma_\mathrm{res}\rangle$ represent the width of the spatially resolved velocity distribution and the average of the spatially resolved Doppler velocity width, respectively.
These results are supported by the analytical formulation of Sun-as-a-star spectra under the assumptions of a homogeneous slab, a normal distribution of velocities, and optically thin plasma (Equation \ref{eq:final}).
The result $v_\mathrm{int}\approx\langle v_\mathrm{res}\rangle$ indicates that the Gaussian central velocity can be used to trace the bulk motion of erupting prominences.
Furthermore, for the event on 2021 July 31, in which the prominence was accelerating, we confirmed that $v_\mathrm{int}$ is directly related to the CME core speed.
The result $\sigma_\mathrm{int}\approx\sqrt{\Delta v_\mathrm{res}^2+\langle\sigma_\mathrm{res}\rangle^2}$ indicates that $\sigma_\mathrm{int}$ reflects the width of the spatially resolved velocity distribution $\Delta v_\mathrm{res}$, in the regime where $\Delta v_\mathrm{res} \gg \langle\sigma_\mathrm{res}\rangle$, although the effects of optical thickness and microturbulent velocity should be carefully considered.
These results imply that not only bulk motions ($\langle v_\mathrm{res}\rangle$) but also internal kinematic motions ($\Delta v_\mathrm{res}$) of erupting prominences can be inferred from spatially integrated H$\alpha$ spectra.
This study provides a robust physical interpretation of Gaussian fitting applied to stellar prominence eruptions, contributing to a more accurate understanding of stellar prominence dynamics and their connection to stellar CMEs based on unresolved observations.

% \software{sunpy \citep{Sunpy2020ApJ}}

\begin{acknowledgments}
The authors thank the anonymous referee for constructive
comments that significantly improved the quality of this paper.
We express our sincere gratitude to the staff of the Hida and
Kwasan Observatories for developing and maintaining the
instruments and daily observation.
We wish to thank K. Shibata, K. Ikuta, T. Tokuno, K. Namekata, and K. Ichimoto for their constructive comments on this study.
This work was supported by JST SPRING, grant No.
JPMJSP2110 (T.O.) and JSPS KAKENHI Grant No. JP26KJ0432 (T.O.).
\end{acknowledgments}

%=================================================================

%#################
%------------------------------------

\appendix

\section{Relation between Standard Deviation and Interquartile Range for the Normal Distribution}\label{SigIQR}
Here, we describe the relationship between the standard deviation and the interquartile range ($IQR$) for a parameter that follows a normal distribution. Let us consider a measured quantity $x$ that follows a normal distribution with average $\mu$ and standard deviation $\sigma$. The probability density function of this distribution is given by

\begin{equation}\label{Eq:APP:ProbFunc}
    p(x)=\frac{1}{\sqrt{2\pi}\sigma}\times\exp\left[-\frac{(x-\mu)^2}{2\sigma^2}\right].
\end{equation}
The first and third quartiles ($Q_1$ and $Q_3$) satisfy the following equations from their definition:

\begin{equation}\label{Q1}
    \int_{-\infty}^{Q_{1}}p(x)~\mathrm{d}x=1/4,
\end{equation}

and

\begin{equation}\label{Q3}
    \int_{-\infty}^{Q_{3}}p(x)~\mathrm{d}x=3/4.
\end{equation}

By taking the difference between Equation \ref{Q1} and \ref{Q3}, we obtain

\begin{equation}\label{Q1Q3}
    \int_{Q_1}^{Q_{3}}p(x)~\mathrm{d}x=1/2.
\end{equation}

Since $Q_1=\mu-IQR/2$ and $Q_3=\mu+IQR/2$ and  the $p(x)$ is symmetric with respect to $x=\mu$, Equation \ref{Q1Q3} can be rewritten as

\begin{equation}
    2\int_{\mu}^{\mu+IQR/2}p(x)~\mathrm{d}x=1/2.
\end{equation}

By changing variable to $y=(x-\mu)/(\sqrt{2}\sigma)$ and using Equation \ref{Eq:APP:ProbFunc},

\begin{equation}\label{Eq:APP:A6}
    \frac{2}{\sqrt{\pi}}\int_{0}^{IQR/(2\sqrt{2}\sigma)}\exp(-y^2)~\mathrm{d}y=1/2.
\end{equation}

By using the error function $\mathrm{erf}(x)=\frac{2}{\sqrt{\pi}}\int_{0}^{x}\exp{(-y^2})~\mathrm{d}y$, Equation \ref{Eq:APP:A6} can be rewritten as

\begin{equation}
    \mathrm{erf}\left(\frac{IQR}{2\sqrt{2}\sigma}\right)=1/2.
\end{equation}
Therefore, we finally get the relation between $\sigma$ and $IQR$ as 

\begin{equation}
    \sigma=\frac{IQR}{2\sqrt{2}~\mathrm{erf}^{-1}(1/2)} \approx0.74\times IQR,
\end{equation}
where $\mathrm{erf}^{-1}$ denotes the inverse error function.

\section{Comparison with the Standard Deviation of Spatially Resolved Velocity Distribution}\label{Re:STD}
This Section shows the results of the comparisons between $\sigma_\mathrm{int}$ and the standard deviation of spatially resolved velocity distribution.
The standard deviation ($\mathrm{STD}$) is defined as

\begin{equation}
    \mathrm{STD}=\sqrt{\frac{1}{N}\sum_{i=1}^{N}(v_{\mathrm{res},i}-\langle v_\mathrm{res}\rangle)^2}.
\end{equation}

\begin{figure}[t!]
\centering
\includegraphics[width=16cm]{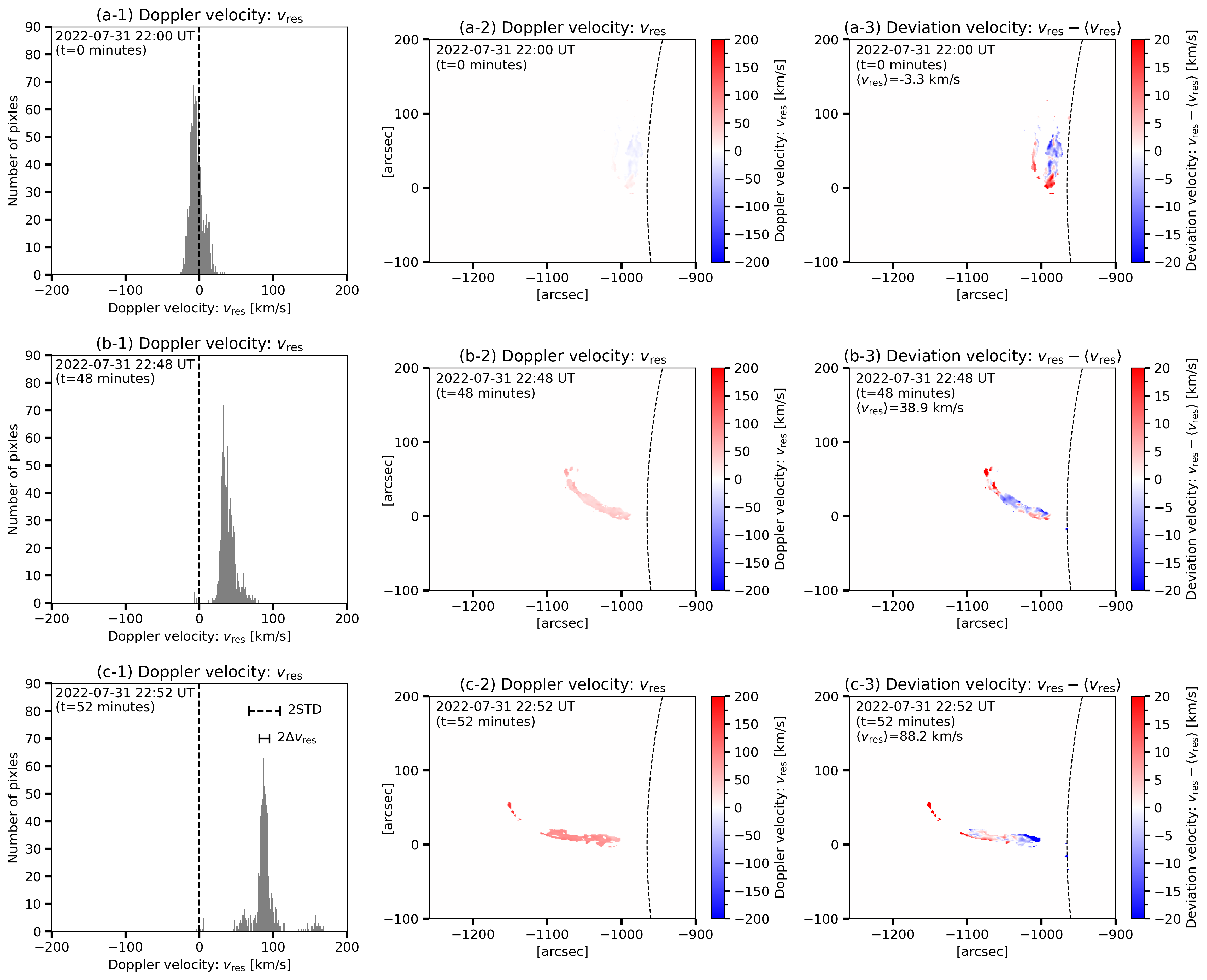}
\caption{
Results of the cloud-model fitting for the event on 2022 July 31.
Panels (a-1), (b-1), and (c-1) show the histograms of the spatially resolved Doppler velocity $v_\mathrm{res}$ at 22:00 UT ($t = 0$ minutes from 22:00 UT), 22:48 UT ($t = 48$ minutes), and 22:52 UT ($t = 52$ minutes), respectively.
The black vertical dashed line indicates the spatially resolved Doppler velocity of 0 km s$^{-1}$.
Panels (a-2), (b-2), and (c-2) show the spatial maps of the spatially resolved Doppler velocity $v_\mathrm{res}$ at 22:00 UT ($t = 0$ minutes), 22:48 UT ($t = 48$ minutes), and 22:52 UT ($t = 52$ minutes), respectively.
Panels (a-3), (b-3), and (c-3) show the spatial maps of the deviation velocity $v_\mathrm{res}-\langle v_\mathrm{res}\rangle$ at 22:00 UT ($t = 0$ minutes), 22:48 UT ($t = 48$ minutes), and 22:52 UT ($t = 52$ minutes), respectively.
In panel (c-1), twice the standard deviation (2STD) and twice the $IQR$-based width of the velocity distribution ($2\Delta v_\mathrm{res}$) are indicated by the black dashed and solid horizontal lines, respectively.
}
\label{03}
\end{figure}

\begin{figure}[t!]
\centering
\includegraphics[width=16cm]{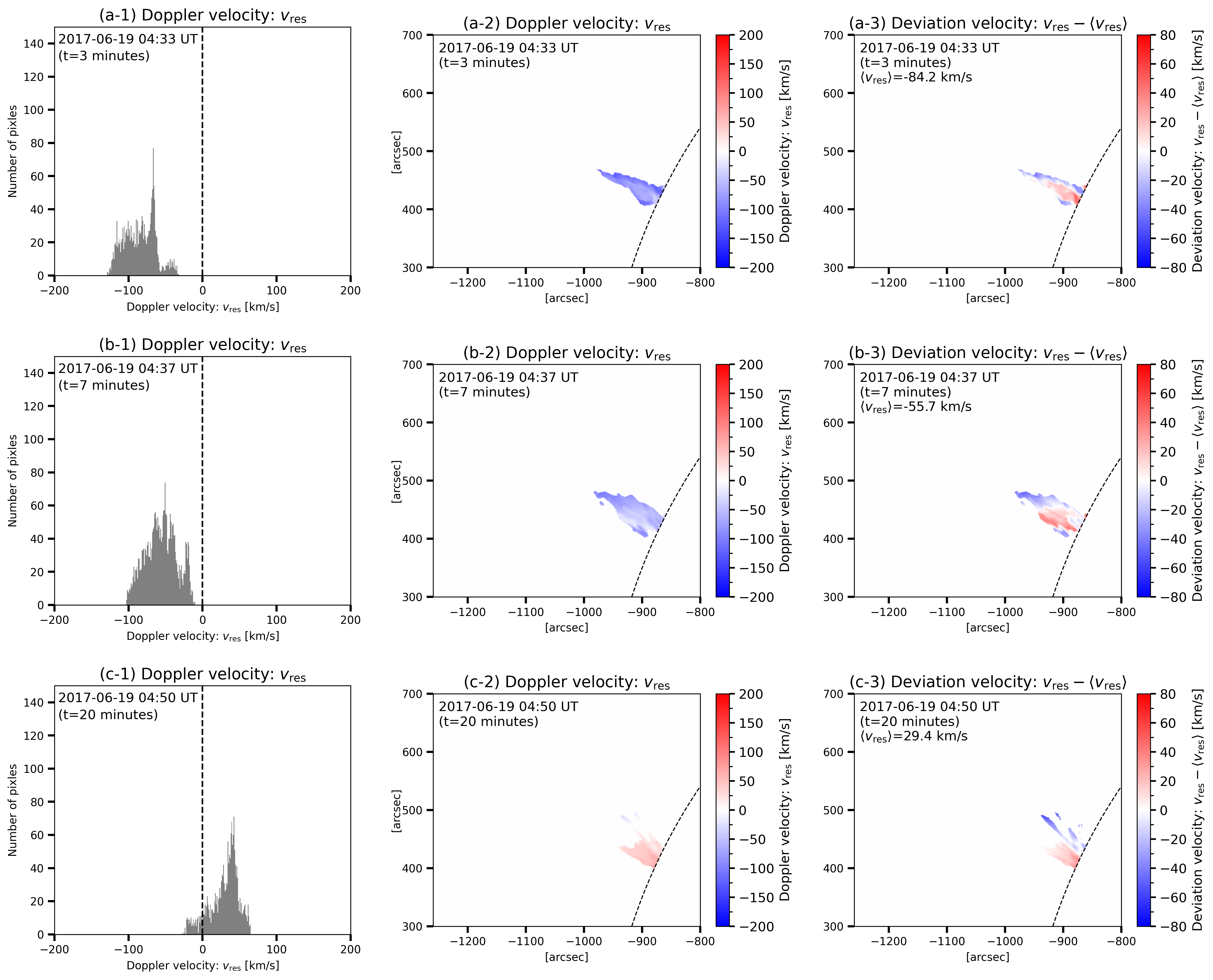}
\caption{Same as Figure \ref{03}, but for the event on 2017 June 19.}
\label{04}
\end{figure}

\begin{figure}[t!]
\centering
\includegraphics[width=16cm]{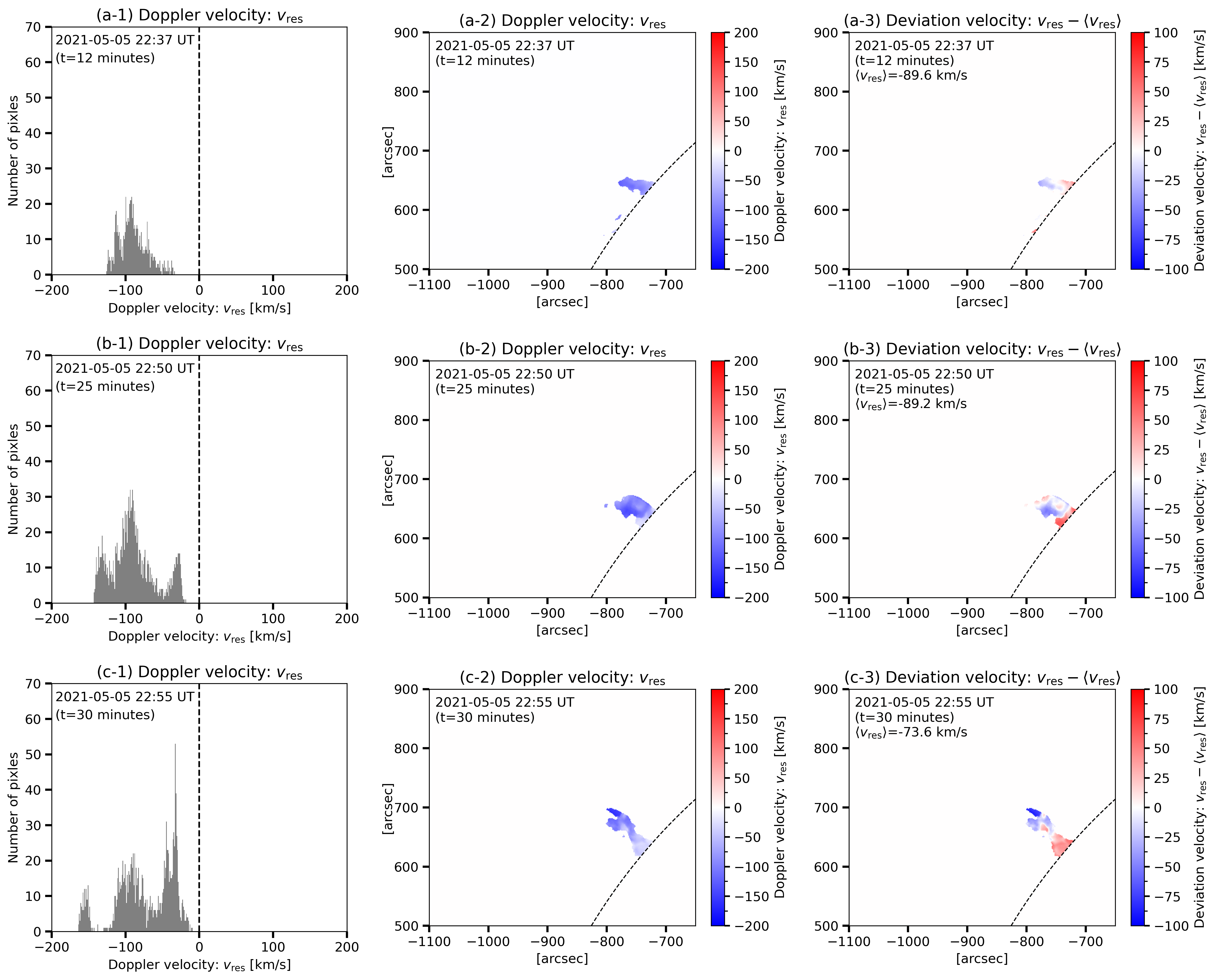}
\caption{Same as Figure \ref{03}, but for the event on 2021 May 5.}
\label{05}
\end{figure}

\begin{figure}[t!]
\centering
\begin{interactive}{animation}{out_20220731.mp4}
        \includegraphics[width=11cm]{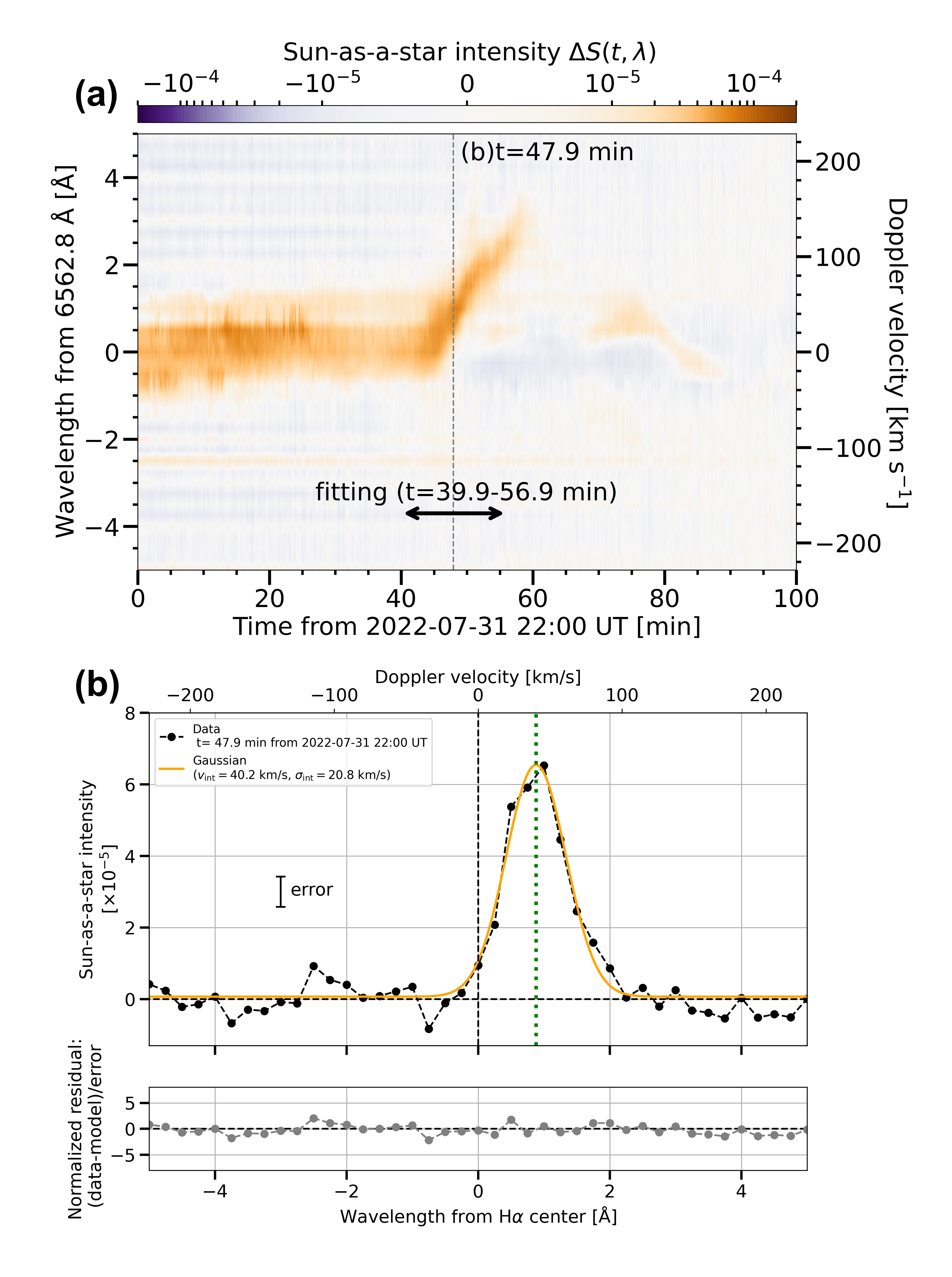}
\end{interactive}
\caption{
Results of the Sun-as-a-star analysis and the Gaussian fitting for the event on 2022 July 31.
(a) The differenced Sun-as-a-star H$\alpha$ spectra $\Delta S$ for the event on 2022 July 31 are shown as a two-dimensional color map. The post-eruption phase without the target prominence is used as the reference for $\Delta S$. Orange and purple indicate emission and absorption relative to the post-event state, respectively. The time range for the Gaussian fitting ($t = 39.9$–56.9 minutes from 22:00 UT) is indicated by the black horizontal double-headed arrow.
The gray vertical dotted line indicates the time for the example in panel (b) ($t = 48$ minutes).
(b) Result of the Gaussian fitting of $\Delta S$ at $t = 47.9$ minutes from 22:00 UT on 2022 July 31.
The black points indicate $\Delta S$ at $t = 47.9$ minutes, while the orange line represents the result of the Gaussian fitting.
The green vertical dotted line indicates the derived Gaussian central velocity (40.2 km s$^{-1}$).
The uncertainty estimated from the scattering of  the continuum level is plotted as the black solid vertical line.
The bottom panel indicates the normalized residuals with the gray dots.
An animation covering $t = 39.9$–56.9 minutes from 22:00 UT is available online,
which displays the Doppler velocity maps corresponding to the middle panels in Figure \ref{03}, the results of Gaussian fitting, and trajectories in comparisons between spatially resolved and Sun-as-a-star velocities in Figure \ref{09} and Figure \ref{12} (b).
The duration of the animation is 8 seconds.
}
\label{06}
\end{figure}

\begin{figure}[t!]
\begin{interactive}{animation}{out_20170619.mp4}
        \includegraphics[width=11cm]{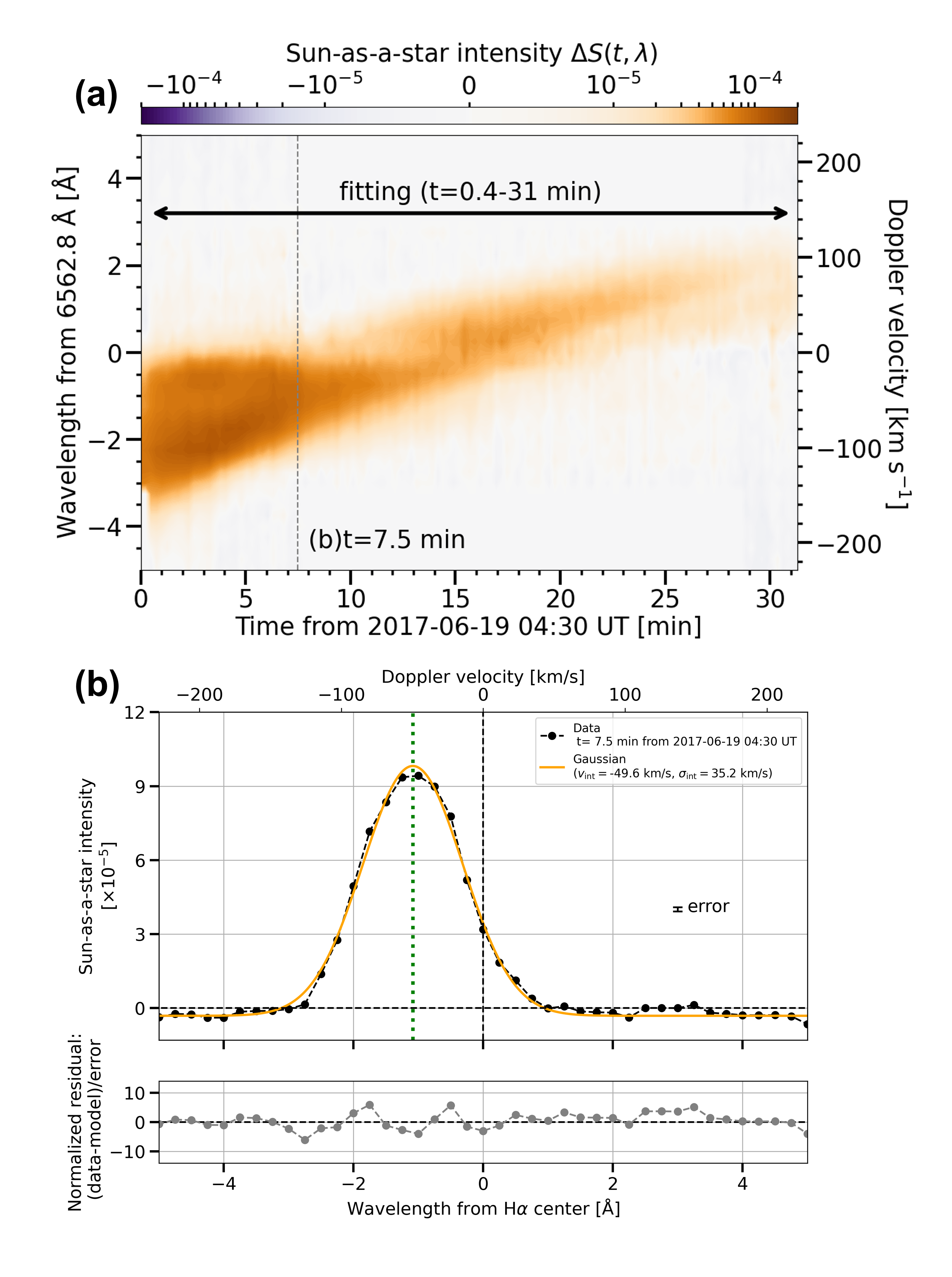}
\end{interactive}
\caption{Same as Figure \ref{06}, but for the event on 2017 June 19.
An animation covering $t = 0.4$–31 minutes from 04:30 UT is available online,
which displays the Doppler velocity maps corresponding to the middle panels in Figure \ref{04}, the results of Gaussian fitting, and trajectories in comparisons between spatially resolved and Sun-as-a-star velocities in Figure \ref{10} and Figure \ref{13} (b).
The duration of the animation is 12 seconds.
}
\label{07}
\end{figure}

\begin{figure}[t!]
\begin{interactive}{animation}{out_20210505.mp4}
        \includegraphics[width=11cm]{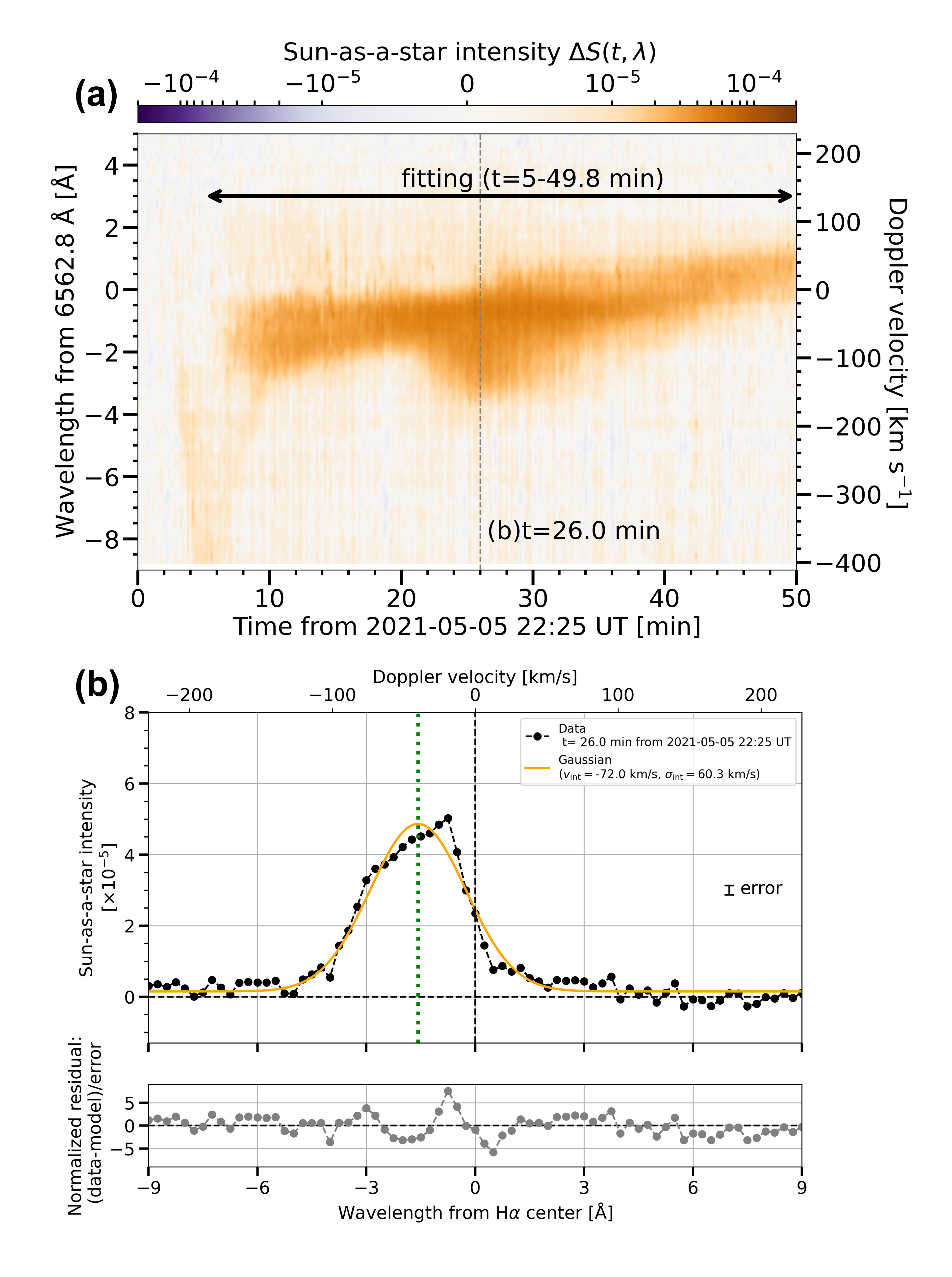}
\end{interactive}
\caption{
Same as Figure \ref{06}, but for the event on 2021 May 5.
We note that the wavelength range in panel (a) spans from -9 {\AA} to +5 {\AA}, differing from those in Figures \ref{06}(a) and \ref{07}(a), which range from -5 {\AA} to +5 {\AA}.
We also note that the wavelength range in panel (b) spans from -9 {\AA} to +9 {\AA}, differing from those in Figures \ref{06}(b) and \ref{07}(b), which range from -5 {\AA} to +5 {\AA}.
An animation covering $t = 5$–49.8 minutes from 22:25 UT is available online,
which displays the Doppler velocity maps corresponding to the middle panels in Figure \ref{05}, the results of Gaussian fitting, and trajectories in comparisons between spatially resolved and Sun-as-a-star velocities in Figure \ref{11} and Figure \ref{14} (b).
The duration of the animation is 22 seconds.
}
\label{08}
\end{figure}

\begin{figure}[t!]
\centering
\includegraphics[width=14cm]{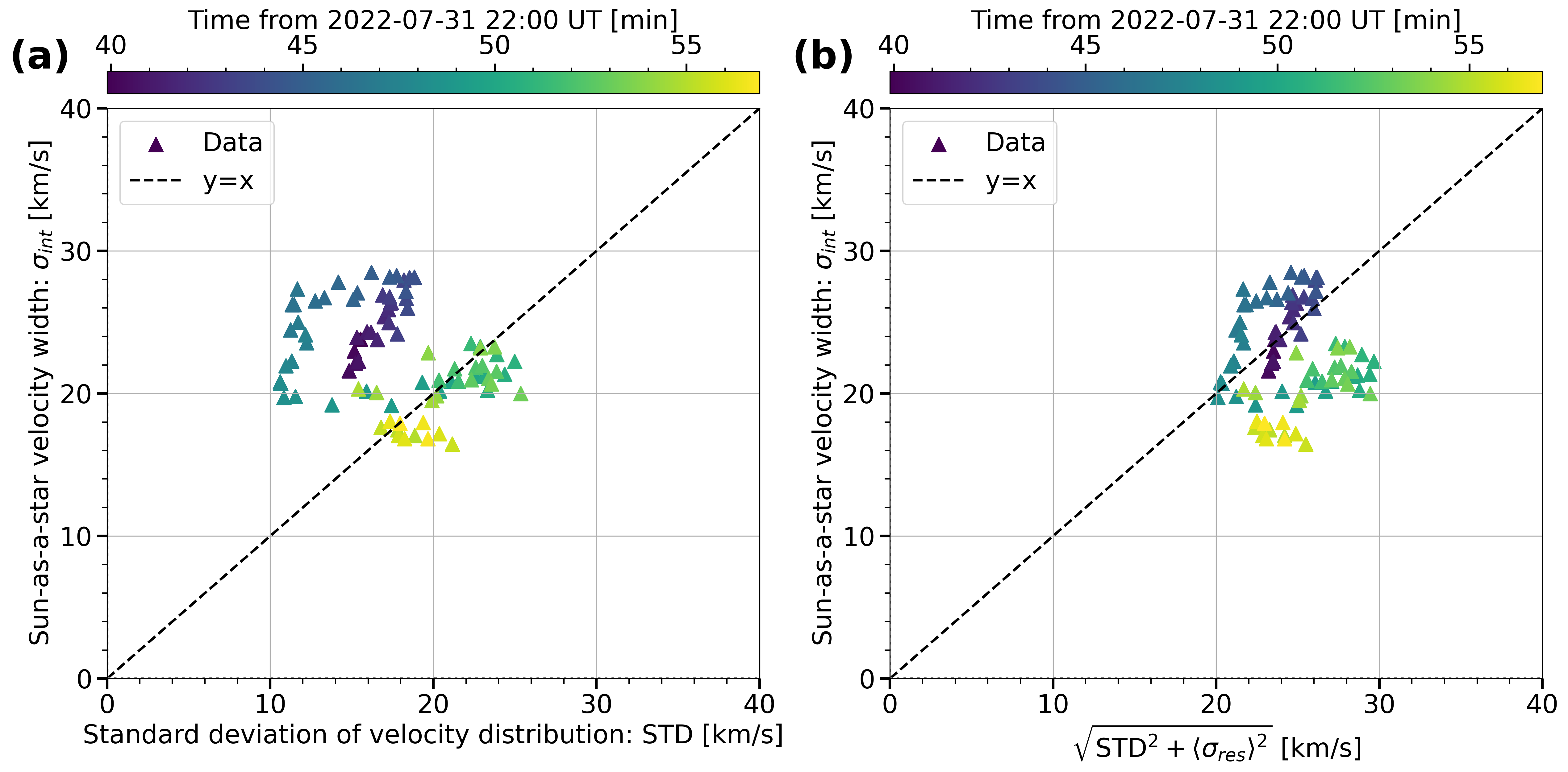}
\caption{(a) Comparison between standard deviations of the spatially resolved velocity distribution ($\mathrm{STD}$) and Sun-as-a-star velocity widths ($\sigma_\mathrm{int}$) for the event on 2022 July 31.
The colored points represent $\mathrm{STD}$ versus $\sigma_\mathrm{int}$.
The color indicates the time from 22:00 UT on 2022 July 31, in units of minutes.
The black dashed line indicate the one-to-one ($y=x$) relation.
(b) Same as panel (a), but for the comparison between $\sqrt{\mathrm{STD}^2+\langle\sigma_\mathrm{res}\rangle^2}$ and $\sigma_\mathrm{int}$.}
\label{15}
\end{figure}

\begin{figure}[h]
\centering
\includegraphics[width=14cm]{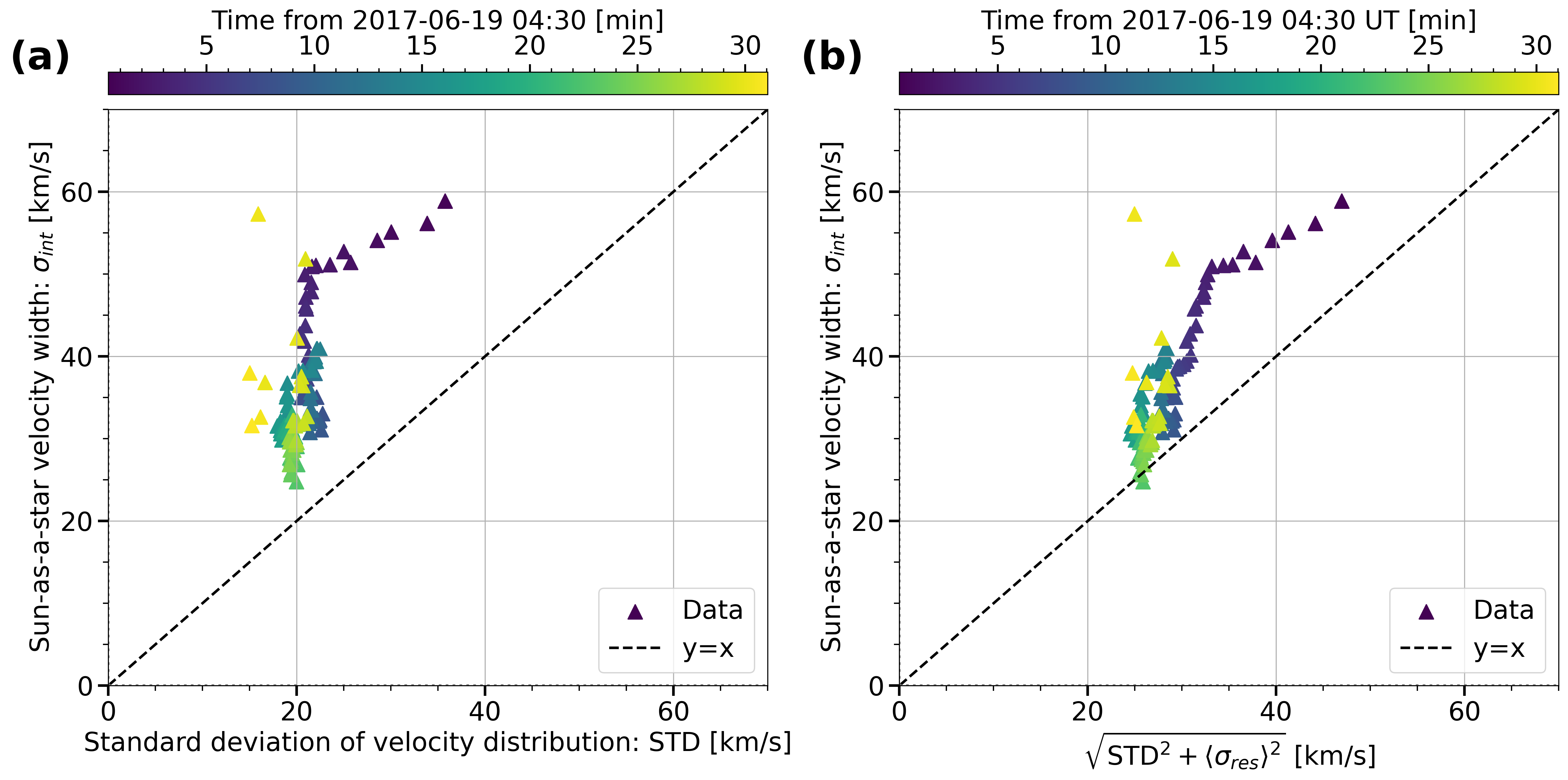}
\caption{Same as Figure \ref{15}, but for the event on 2017 June 19.}
\label{16}
\end{figure}

\begin{figure}[h]
\centering
\includegraphics[width=14cm]{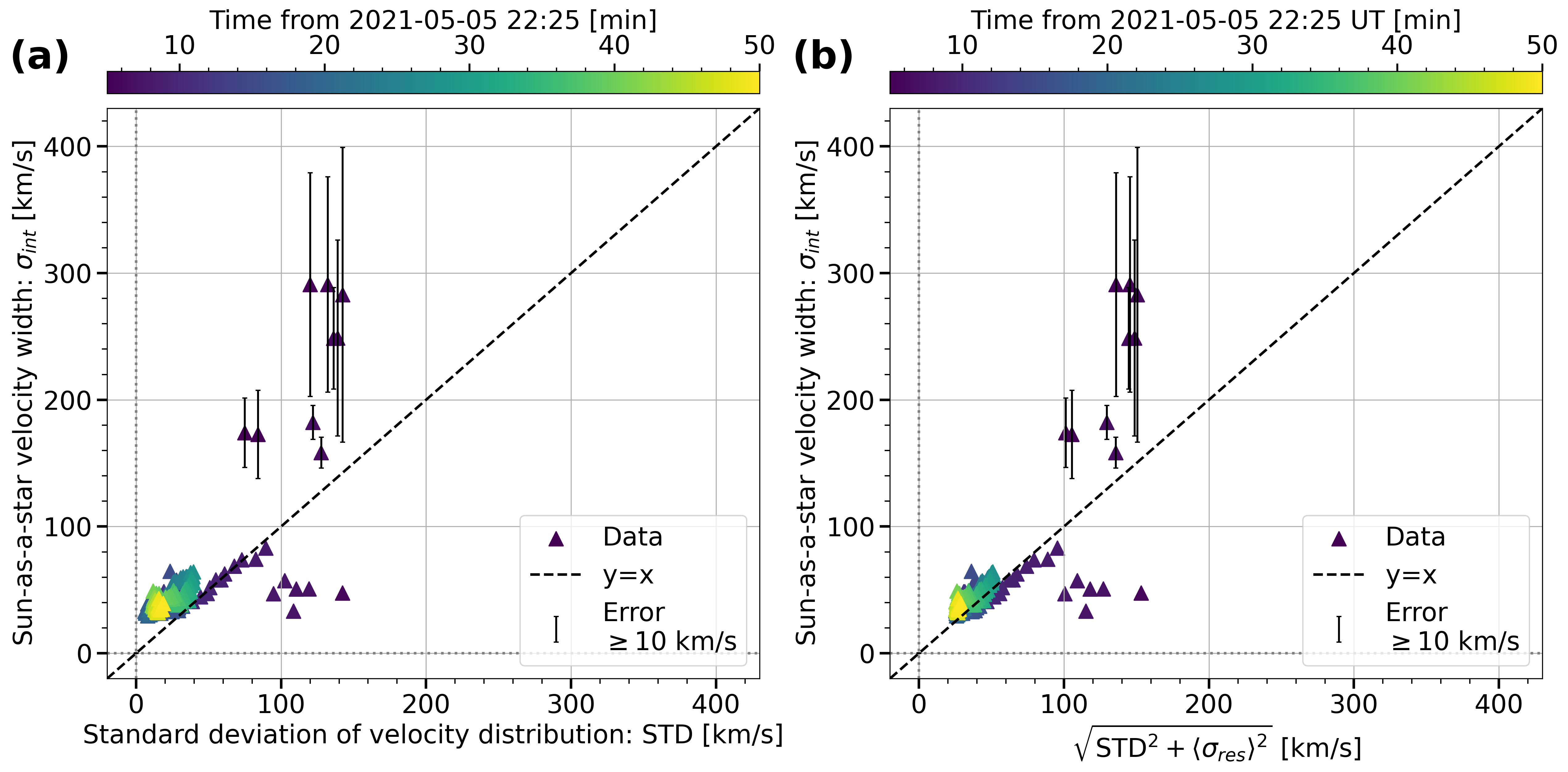}
\caption{Same as Figure \ref{15}, but for the event on 2021 May 5.
Errors equal to or larger than 10 km s$^{-1}$ are shown by the black solid lines.}
\label{17}
\end{figure}

Figure \ref{15} (a) shows the comparison between $\mathrm{STD}$ and $\sigma_\mathrm{int}$ for the event on 2022 July 31, while Figure \ref{15} (b) shows the comparison between $\sqrt{\mathrm{STD}^2+\langle\sigma_\mathrm{res}\rangle^2}$ and $\sigma_\mathrm{int}$ for the same event.
Figure \ref{16} and Figure \ref{17} are the same as Figure \ref{15} but for the events on 2017 June 19 and 2021 May 5, respectively.
The colors in Figures~\ref{15}, \ref{16}, and \ref{17} indicate the time from 22:00~UT on 2022 July 31, 04:30~UT on 2017 June 19, and 22:25~UT on 2021 May 5, respectively, in minutes.
Uncertainties of 10 km s$^{-1}$ or greater are shown as error bars for the event on 2021 May 5.
For the other event, uncertainties are smaller than 10 km s$^{-1}$.
In the case of the event on 2022 July 31, the results for $\mathrm{STD}$ are similar to those for $\Delta v_\mathrm{res}$ during $t\approx40-48$ minutes in both panel (a) and (b).
However, $\sigma_\mathrm{int}$ is systematically lower than $\mathrm{STD}$ and $\sqrt{\mathrm{STD}^2+\langle\sigma_\mathrm{res}\rangle^2}$ after $t\approx48$ minutes in Figure \ref{15} (a) and (b).
The cause of this difference is that $\mathrm{STD}$ is sensitive to the tail of the distribution.
The tail originates from the faint and fast leading part of the prominence (see Figure \ref{03}), which is nearly invisible in the Sun-as-a-star spectra and therefore difficult to trace.
In the cases of the events on 2017 June 19 and 2021 May 5, the results for $\mathrm{STD}$ are similar to those for $\Delta v_\mathrm{res}$. 

\clearpage

%==========================================
%Figures

%fig 1
 
%fig 2

%fig 3

% fig 4

% fig 5

%fig 7

%fig 8
%=================
%=================

%fig 09

% fig 10

%fig 11

%fig 12

%fig 13

%fig 14

%fig 15

%fig 16

% fig 17
%============================================
\clearpage
\bibliography{sample631}{}
\bibliographystyle{aasjournal}
\end{document}